\documentclass[aps,prd,twocolumn,nofootinbib,superscriptaddress,authoryear]{revtex4-2}

\usepackage[utf8]{inputenc}
\usepackage{amsmath,amssymb}
\usepackage{graphicx}
\usepackage{hyperref}
\usepackage{xcolor}

\usepackage{comment}
\usepackage{orcidlink}

\usepackage{aas_macros}

\def\AK{{\tt AthenaK }}
\def\Le{{\rm{Le}}}
\usepackage{xspace}
\newcommand{\aobo}{\textrm{AU$_1$B$_1$}\xspace}
\newcommand{\aobt}{\textrm{AU$_1$B$_2$}\xspace}
\newcommand{\atbo}{\textrm{AU$_2$B$_1$}\xspace}

\newcommand{\athbo}{\textrm{AU$_3$B$_1$}\xspace}
\newcommand{\athbt}{\textrm{AU$_3$B$_2$}\xspace}

\newcommand{\sobo}{\textrm{R$_1$B$_1$}\xspace}
\newcommand{\sobt}{\textrm{R$_1$B$_2$}\xspace}

\newcommand{\sthbo}{\textrm{R$_3$B$_1$}\xspace}
\newcommand{\sthbt}{\textrm{R$_3$B$_2$}\xspace}

\newcommand{\alfven}{Alfv\'en }

\begin{document}

\title{Rotational regimes of magnetic field relaxation in newborn neutron stars and their gravitational-wave signatures}

\author{Raj Kishor Joshi\,}
\email[]{rjoshi@camk.edu.pl}	
\affiliation{Nicolaus Copernicus Astronomical Center, Polish Academy of Sciences, Bartycka 18, 00-716, Warsaw, Poland}
\author{William Cook\,}
\affiliation{Mathematical Sciences and STAG Research Centre,
	University of Southampton, Southampton SO17 1BJ, United Kingdom}
\author{Brynmor Haskell\,}
\affiliation{Department of Physics, University of Milan, Via Celoria 16, 20133 Milano, Italy}
\affiliation{INFN, Sezione di Milano, Via Celoria 16, 20133 Milano, Italy}
\affiliation{Nicolaus Copernicus Astronomical Center, Polish Academy of Sciences, Bartycka 18, 00-716, Warsaw, Poland}
\author{Sebastiano Bernuzzi\,}
\affiliation{Theoretisch-Physikalisches Institut, Friedrich-Schiller-Universit{\"a}t Jena, 07743, Jena, Germany}
\date{\today}

\begin{abstract}
We investigate the evolution of unstable poloidal magnetic field
configurations in rotating neutron stars using three-dimensional general relativistic magnetohydrodynamic 
simulations, focusing on how rotation modulates the growth and
saturation of the Tayler instability.
We identify two distinct evolutionary regimes determined by the
competition between the \alfven crossing timescale and the rotation
period. In the magnetically dominated regime, where the \alfven
timescale is shorter than the rotation period, the Tayler instability
drives rapid field decay. The surviving field
is a weak, poloidal-dominated configuration. In the
rotationally dominated regime, the Coriolis force lengthens the
instability timescale and differential winding amplifies the toroidal
field to a level comparable to or exceeding the poloidal component,
producing a long-lived, strongly axisymmetric configuration. 
The separation is also imprinted on the magnetic energy spectra, the harmonic
content of the field, its helicity budget, and in stellar oscillation modes. 
The magnetically dominated regime is also the stronger
gravitational wave emitter on dynamical timescales, with the instability
exciting the stronger fundamental quasi-radial and quadrupole modes, their
overtones, and rotationally supported inertial modes, and driving them
into the nonlinear regime where phase-locked combination frequencies
appear. These mode signatures make newly born magnetars promising
targets for next-generation gravitational wave observatories.
\end{abstract}

\maketitle

\section{Introduction}

Neutron stars (NSs) are among the densest astrophysical objects in
the universe, with interior conditions that combine strong gravity,
extreme densities above nuclear saturation density, and very strong
magnetic fields, which in the so-called magnetars can exceed the
Schwinger critical field of Quantum Electrodynamics and reach
strengths above $B \approx 10^{15}$\,G~\cite{Duncan:1992a,
Thompson:1996, Kaspi:2017fwg}.

The magnetic field plays a key role in the physics of NSs. It governs
not only the dynamics of the magnetosphere and the electromagnetic
emission processes that produce the radiation detected from Earth,
but also affects the interior dynamics of the star and its
gravitational wave (GW) emission~\cite{Haskell:2007bh, Lander:2012a,
Lasky:2015olc}.  The extreme phenomenology of magnetars, including
Soft Gamma Repeaters and Anomalous X-ray Pulsars is thought to
be powered by the decay and instability of their strong internal
magnetic fields~\cite{Kaspi:2017fwg, Rea:2010, Turolla:2015mwa}.

The topology of the field in the interior and close to the surface
is, however, very poorly constrained. Most observational inferences, primarily from pulsar timing, probe only the large-scale field
structure near the light cylinder, far from the star, where a
dipolar description is generally adequate~\cite{Shapiro:1983du}.
In contrast, recent NICER observations have revealed a substantially
more complex magnetic geometry close to the stellar surface, with
clear evidence for strong multipolar structure~\cite{Bilous:2019,
Riley:2021pdl, Salmi:2024}.

Understanding the internal magnetic field topology and its stability
is crucial to a wide range of phenomena: magnetar flares, secular magnetic evolution through Hall drift and
ambipolar diffusion ~\cite{Igoshev:2021, Igoshev:2025NatAs...9..541I,
Igoshev:2026ApJ..1000..291I}, and the possibility of continuous gravitational
wave emission from magnetically deformed
stars~\cite{Haskell:2007bh, Lander:2012a,Haskell:2023yrv}.
Early analytical work established that both purely poloidal and
purely toroidal field configurations are generically unstable, the former to the non-axisymmetric kink instability of the poloidal
field~\cite{Markey:1973a, Flowers:1977a} and the latter to the Tayler
instability~\cite{Tayler:1973a} on timescales
comparable to the \alfven crossing time. The idea of twisted-torus
configurations, combining poloidal and toroidal components, has
therefore emerged as the favoured stable geometry in both Newtonian
and relativistic contexts~\cite{Braithwaite:2005md, Braithwaite:2009, Lasky:2011un,
Ciolfi:2012en, Ciolfi:2013dta, Sur:2021awe, Cook:2025zzy}.

Studying the stability of these configurations remains challenging.
Whether stable magnetic equilibria exist in barotropic stars
remains debated. \citet{Lander:2012a} and \citet{Mitchell:2015}
have conjectured that barotropic models are dynamically
unstable, a view supported by the observation that stable
stratification provided by entropy gradients in main-sequence
stars and composition gradients in neutron stars plays a
crucial role in stabilising the field~\cite{Reisenegger:2009,
Akgun:2013}. Non-barotropic models, which include this
stabilising effect, are therefore more likely to admit
long-lived magnetic equilibria. While semi-analytic
methods can be used to construct magnetic NS equilibria in both
Newtonian gravity and General Relativity (GR), including physical
effects such as stratification, superconductivity, and the solid
crust~\cite{Haskell:2007bh, Lander:2012a, Ciolfi:2013dta,
Gusakov:2017uam, Sur:2021, Fujisawa:2023}, numerical
evolutions are needed to probe the dynamical stability of such
configurations.

Previous efforts in Newtonian MHD~\cite{Braithwaite:2005md,
Braithwaite:2009, Sur:2020hwn, Sur:2021awe} and
GRMHD~\cite{Ciolfi:2012en, Ciolfi:2013dta, Kiuchi:2011yt, Cook:2023bag, Cook:2025zzy, Capobianco:2026} have demonstrated that purely poloidal and purely toroidal configurations
are dynamically unstable. The varicose and kink modes of the Tayler
instability~\cite{Tayler:1973a}, which develop on the
\alfven crossing timescale, drive the system toward a mixed
configuration through non-axisymmetric fluid
motions~\cite{Sur:2020hwn, Sur:2021awe, Cook:2025zzy} and drive the field toward mixed poloidal--toroidal structures. Furthermore, \citet{Cook:2025zzy} have
shown that turbulence plays a key role in the development of the
instability and the transfer of magnetic helicity.\\

The end state of this relaxation has recently been characterised in detail.
\citet{Capobianco:2026} evolved magnetised stars carrying an external
dipole together with a mixed poloidal--toroidal interior, varying the
initial toroidal fraction up to $90\%$ of the magnetic energy. In
every case the field relaxed toward a mixed configuration retaining no
more than ${\sim}10\%$ of its energy in the toroidal component, 
and this state was established within few \alfven crossing times. The
preferred mixed field geometry with a toroidal component weaker than the poloidal 
is therefore reached regardless of how much toroidal
field is supplied initially, at least in the absence of rotation.\\

A key element missing from this picture is the effect of rotation.
NSs are rapidly rotating objects, with periods that can be as short
as milliseconds, and rapid rotation can play a significant role in
stabilising magnetic configurations by suppressing the growth of
non-axisymmetric instabilities through the Coriolis
force~\cite{Pitts:1985}. 
Recent work in GRMHD by \citet{Pinas:2025}
has indeed shown that rotation can significantly delay the onset
of instabilities of poloidal magnetic fields, producing longer-lived
configurations. However, a systematic study of the competition
between magnetic and rotational timescales across the full parameter
space relevant to the observed NS population has been lacking.

We quantify this competition through the Lehnert number
$\Le \equiv P/\tau_{\rm A}$, the ratio of the rotation period to the
Alfv\'en crossing time. In a companion paper \citep{2026arXiv260907647K} we
showed that the evolution and final configuration of internal field is governed by this
parameter, and used the resulting criterion to constrain the birth
configurations of the observed neutron star population. 

A complementary confirmation of this separation was presented by
\citet{2026arXiv261028609R}, who evolved strongly magnetised supramassive
neutron stars close to the mass-shedding limit, using a microphysical
equation of state and poloidal fields up to $\sim 10^{17}$~G, and found
the evolution to be governed by the Lehnert number.

In this study we broaden the simulation 
set of \citet{2026arXiv260907647K} to a wider range of rotation
rates and field strengths, and ask how the two configurations differ beyond
their energetics. We examine the spectral and harmonic content of the field,
its helicity, the stellar oscillation modes excited by the magnetic
reorganisation, and the resulting gravitational-wave emission, and we assess
the robustness of these results against the Cowling approximation.

This paper is organised as follows. Section~\ref{sec:methods}
describes the numerical setup, initial conditions, and diagnostics.
The results are presented in Section~\ref{sec:results}. 
Section~\ref{subsec:field} characterises the two evolutionary regimes
through the differences in their large-scale energetics
(Section~\ref{sec:energetics}), the harmonic content and mode
decomposition of the field (Sections~\ref{sec:lm_maps} and
\ref{sec:modes}), its helicity (Section~\ref{sec:helicity}), and the
distribution of magnetic energy across scales as measured by the energy
spectra (Section~\ref{sec:turb}).
Section~\ref{sec:cowling} presents the comparison with the Cowling
approximation. In Section~\ref{sec:qnm} we analyse the stellar pulsations, mode
excitation and the coupling between the excited modes, and in
Section~\ref{sec:gw} the resulting gravitational-wave emission.
Section~\ref{sec:conclusions} summarises our results, discusses the
limitations of the present models, and outlines their implications for
future work. The toroidal field growth and the resolution study are
presented in Appendices~\ref{sec:bphigrowth} and \ref{sec:convergence}.

\section{Theoretical and Numerical Framework}
\label{sec:methods}
\subsection{Initial Data and Numerical Methods}
Since our focus is the effect of rotation on magnetic field evolution, the
initial stellar model is a barotrope $P = K\rho^{1 + 1/N}$, with polytropic index $N = 1$, and $K = 100$. During the
evolution we impose an ideal-gas equation of state,
$P = \rho\epsilon(\Gamma - 1)$, with $\Gamma=2$. We simulate a
sequence of uniformly rotating neutron stars at fixed rest mass
$M_0 = 1.506\,M_\odot$, corresponding to the AU sequence of
\citet{Dimmelmeier:2005zk}. We complement this with three
additional relatively slowly rotating models $\rm R_1$--$\rm R_3$, with rotation
periods of order tens of milliseconds, constructed to probe the
rotationally dominated regime at slower rotation period (10-50 ms). All equilibrium models
are generated using the \texttt{RNS} code~\cite{Stergioulas:1994ea};
their properties, central rest-mass density $\rho_c$, gravitational
mass $M$, equatorial coordinate radius $r_e$, polar-to-equatorial
radius ratio $r_p/r_e$, and rotation period $P$ are summarised in
Table~\ref{tab:models}.

The magnetic field is initialised from a purely toroidal vector
potential of the form
\begin{equation}
A_\phi = A_b\,{\rm max}\left(p - 0.04\,p_{\rm max},\, 0\right),
\label{eq:vcpt}
\end{equation}
which generates a purely poloidal field entirely confined within the
stellar interior. The field strength is controlled by the parameter
$A_b$ and is determined by the pressure distribution of the star. In
the $\rm B_1$ series, $A_b = 5$ is held fixed across all models. The
$\rm B_2$ series is constructed by scaling the field strength of each
$\rm B_1$ model to shift it across the boundary at which the \alfven
timescale equals the rotation period, allowing us to isolate the
effect of field strength on the regime transition. The average initial
field strengths for all models are also listed in Table~\ref{tab:models}.

All models were evolved at a resolution of $230$\,m, with representative
models from each regime repeated at $115$\,m. To improve the sampling in
$\Le$, the $\rm AU_1$, $\rm AU_3$, $\rm AU_4$ and $\rm R_3$ configurations
were additionally evolved at further initial field strengths (see Figure ~\ref{fig:mode_evolution} and ~\ref{fig:magnetic_shift}). The $\rm AU_4$ model was also simulated at a further high resolution, $57\,$m.\\
\begin{table*}[t]
    \centering
    \begin{tabular}{lcccccccc}
        \hline
        Model & $\rho_c$ & $M$ & $r_e$ & $r_p/r_e$ & $P$ (ms) & $\langle B_1\rangle (\Le) $ & $\langle B_2 \rangle (\Le)$ \\
        \hline
        AU$_0$ & 1.28 & 1.400 & 8.13  & 1.000  & $\infty$  & 13.04 ($\infty$) & -        \\
        AU$_1$ & 1.165 & 1.404 & 8.71  & 0.919  & 2.39     & 11.09 (0.23)     & 65.97 (1.36)      \\
        AU$_2$ & 1.072 & 1.407 & 9.30  & 0.852  & 1.86     & 9.61  (0.16)     & 48.05 (0.81)     \\
        AU$_3$ & 0.978 & 1.411 & 10.06 & 0.780  & 1.63     & 8.15  (0.13)     & 73.39 (1.16)      \\
        AU$_4$ & 0.883 & 1.415 & 11.14 & 0.698  & 1.52     & 6.72   (0.11)    & 67.28 (1.07)     \\
        AU$_5$ & 0.799 & 1.420 & 13.43 & 0.575  & 1.48     & 5.45   (0.09)    & 43.58 (0.74)    \\
        \hline
        R$_1$  & 1.279  & 1.4000  & 8.127  & 0.9998  & 50.00     & 13.02 (5.22)  & 1.30 (0.52)      \\
        R$_2$  & 1.278  & 1.4001  & 8.13  & 0.9990   & 20.52     & 13.00 (2.14)   & 2.60 (0.43)      \\
        R$_3$  & 1.275  & 1.4004 & 8.15  & 0.9965    & 10.84     & 12.94  (1.13)    & 2.58 (0.23)    \\
        \hline
    \end{tabular}
    \caption{Properties of the equilibrium models and the initial
    volume-averaged magnetic field strengths of the configurations evolved
    from each. All quantities are in geometric units except the rotation
    period, given in milliseconds, and the magnetic field strengths, given in
    units of $10^{15}$~G.}
    \label{tab:models}
\end{table*}

We evolve these models using the code \AK \citep{Stone:2024,Zhu:2024utz,Fields:2024pob} which solves the equations of ideal GRMHD in dynamical spacetime. The spacetime evolution equations are solved as the Z4c free-evolution scheme of 3+1 Einstein equations \cite{Bernuzzi:2009ex,Hilditch:2012fp}; GRMHD equations are solved in Eulerian conservative form using conservative finite-volume methods. The magnetic field is evolved using upwind constrained transport scheme~\cite{Gardiner:2007nc}. Reconstruction of primitive variables at cell interfaces is performed with the {PPMX} scheme \cite{Colella:2008}; numerical fluxes are calculated using Harten--Lax--van Leer--Einfeldt (HLLE) approximate Riemann solver augmented with first-order flux correction \cite{Fields:2024pob}. The time evolution is performed using a 3rd order strong-stability preserving Runge-Kutta scheme \cite{Gottlieb:2009a}. We use a static, block-structured refined Cartesian grid. The finest refinement level spans a cubic domain from $-60$km to $+60$km in each direction. The simulations use a low-density artificial atmosphere. The rest-mass density is floored at $\rho_{\rm floor} = 10^{-16}$ in units $G = c = M_\odot = 1$,
equivalent to $62\,\mathrm{g\,cm^{-3}}$, together with a floor $10^{-14}$ on the temperature $T$. The failures of the conservative-to-primitive inversion are handled by resetting the
affected cell to the floor values. To limit how often that reset is invoked, we
employ first-order flux correction, in which the fluxes of a cell that would
otherwise produce an unphysical state are recomputed with first-order
reconstruction in place of the piecewise-parabolic scheme used elsewhere. The
outer boundaries are outflow-only, so material may leave the domain but none
enters.

\subsection{Diagnostics}
In our simulations, we define several diagnostic quantities to track the evolution of matter and the magnetic field and assess the accuracy of the numerical solution. We monitor the conservation of rest mass 
\begin{equation}
\label{eq:rm}
M_{\rm rest}=\int \rho W \sqrt{\gamma}dx^3
\end{equation}

We also characterise the different contributions to the energy budget namely the kinetic energy, the electromagnetic energy, and the internal energy as 
\begin{equation}
E_{\rm KE}=\int\rho W (W-1)\sqrt{\gamma}dx^3,   
\label{eq:ke}
\end{equation}

\begin{equation}
E_{\rm EM}=\int \left[b^2 \left(W^2-\frac{1}{2}\right) -(\alpha b^0)^2\right]\sqrt{\gamma}dx^3,   
\label{eq:magen}
\end{equation}

\begin{equation}
E_{\rm int}=\int \left[W^2 \rho \epsilon +p(W^2-1)\right]\sqrt{\gamma}dx^3,   
\label{eq:magint}
\end{equation}

where $W$ and $\alpha$ are the Lorentz factor and lapse function
respectively, and $b^\mu$ is the magnetic four-vector measured by the comoving observer
with invariant $b^2 \equiv b_\mu b^\mu$, $\gamma \equiv \det(\gamma_{ij})$ is the determinant of the
spatial metric, and $B^i$ are the magnetic field components measured
by the Eulerian observer.
\\

In addition, we also monitor the total magnetic energy and energy stored in toroidal and poloidal components 
\begin{equation}
E_{\rm B}=\frac{1}{2}\int B_{i}B^{i}\sqrt{\gamma}dx^3,   
\label{eq:ebtot}
\end{equation}

\begin{equation}
E_{\rm B_{tor}}=\frac{1}{2}\int B_{\phi}B^{\phi}\sqrt{\gamma}dx^3,   
\label{eq:tore}
\end{equation}

\begin{equation}
E_{\rm B_{pol}}=E_{\rm B}-E_{\rm B_{tor}}   
\label{eq:pole}
\end{equation}

The magnetic field evolves on a characteristic timescale, referred to as the Alfvén crossing timescale, which is determined as:
\begin{equation}
\tau_A=\frac{2R_{\rm NS}\sqrt{<\rho>}}{<B>},    
\end{equation}
where $<\rho>$ and $<B>$ are the volume average density and magnetic field strength evaluated within the bulk of the star, and $R_{\rm NS}$ is the polar radius of the star.. As these quantities evolve throughout the simulation, we define the Alfven crossing period as follows, following the definition in \cite{Sur:2020hwn}:
\begin{equation}\label{eq:t_cum}
T_A=\int_0^t\frac{dt}{\tau_A(t)}.
\end{equation}
\\

We also characterise the field topology by computing the magnetic
helicity, which measures the linkage and twist of the field lines.

\begin{equation}
H=\int \mathbf{A}\cdot\mathbf{B}\,dV,
\label{eq:helicity}
\end{equation}
where the volume integral is taken over the domain covered by the finest refinement level which completely encloses the star. 
Following \cite{Ciolfi:2012en}, we normalise helicity by a reference value $\tilde{H}=R_{\rm NS}E_{\rm EM}(0)/2$, corresponding to a configuration in which the toroidal and poloidal field components contribute equally.
As \AK evolves $\mathbf{B}$, for the calculation of helicity we reconstruct $\mathbf{A}$ from $\mathbf{B}$ using the cell-by-cell algorithm of \cite{Silberman:2018ioy}.

\section{Results}
\label{sec:results}
The central result of our simulations is that the long-term evolution
of the internal magnetic field depends critically on the competition
between the \alfven crossing timescale and the rotation period,
quantified by the Lehnert number $\Le \equiv P/\tau_A$. Models with
$\Le < 1$ evolve into stable, toroidally dominated configurations,
while those with $\Le > 1$ undergo rapid field decay with only a weak
toroidal component.

We begin with an overview of the three-dimensional
magnetic field structure and instability morphology for representative
models, before characterising the two regimes
quantitatively using the large-scale energetics from the $230$\,m
resolution GR runs, which cover the longest evolutionary timescales
(Section~\ref{sec:energetics}). The underlying field dynamics,
magnetic energy spectra, and helicity evolution are then examined
using the higher resolution $115$\,m runs, which better resolve the
small-scale field reorganisation. In all
cases we focus primarily on the fully dynamical GR simulations, in
which the metric evolves self-consistently with the matter and
electromagnetic fields. The Cowling runs are discussed separately in Section~\ref{sec:cowling},
where a direct comparison of the two sets of simulations assesses the
impact of the dynamical spacetime on field amplification, structure, and
global energetics.

\subsection{Magnetic field evolution and Instabilities}
\label{subsec:field}
\begin{figure*} 
 \centering
 \begin{tabular}{cccc}
 \includegraphics[width=0.25\textwidth]{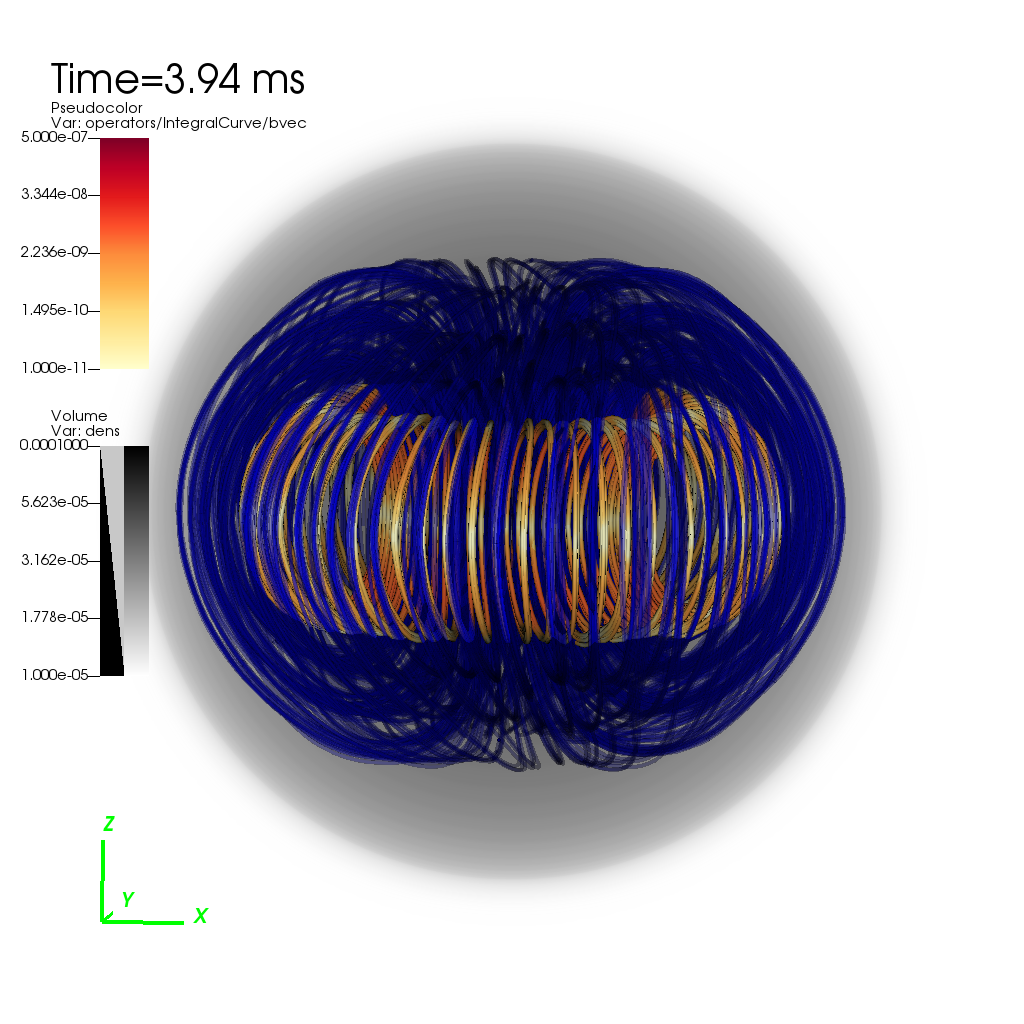} &
 \includegraphics[width=0.25\textwidth]{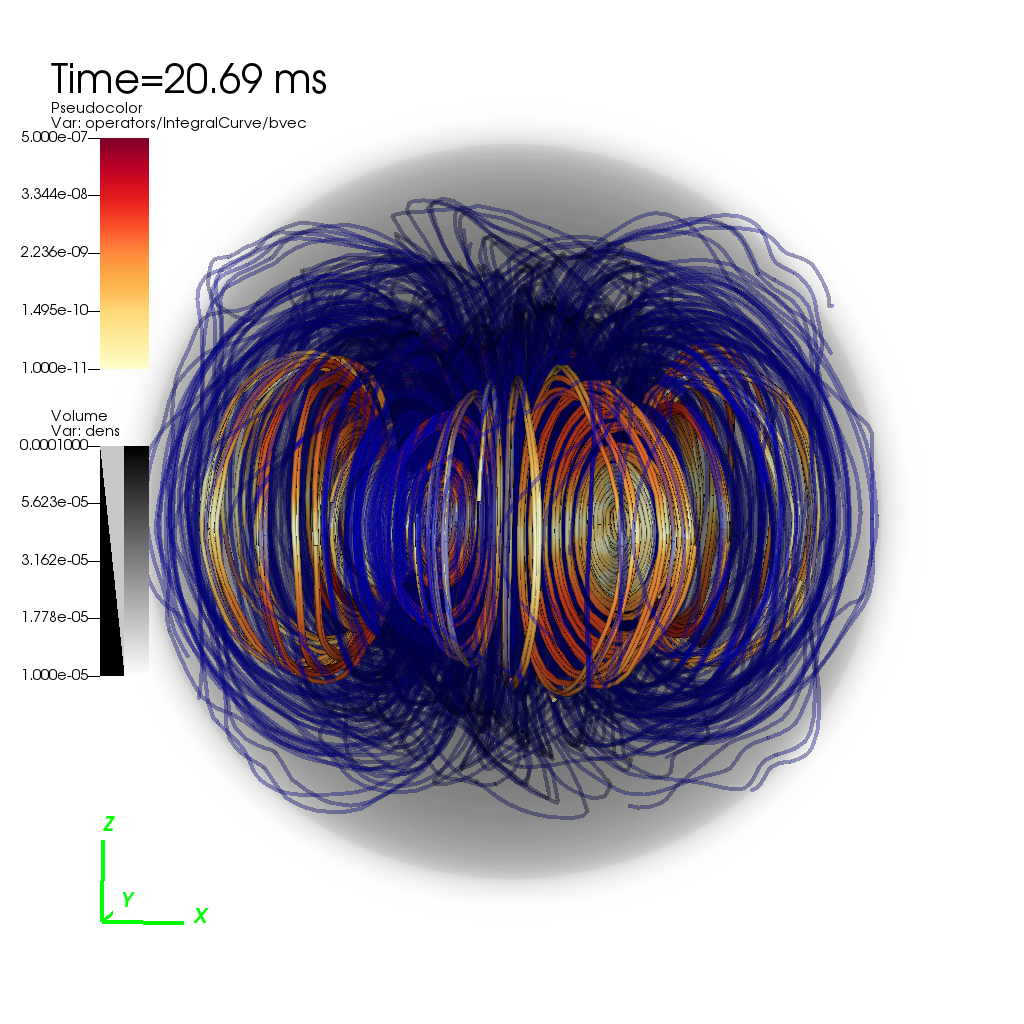} &
 \includegraphics[width=0.25\textwidth]{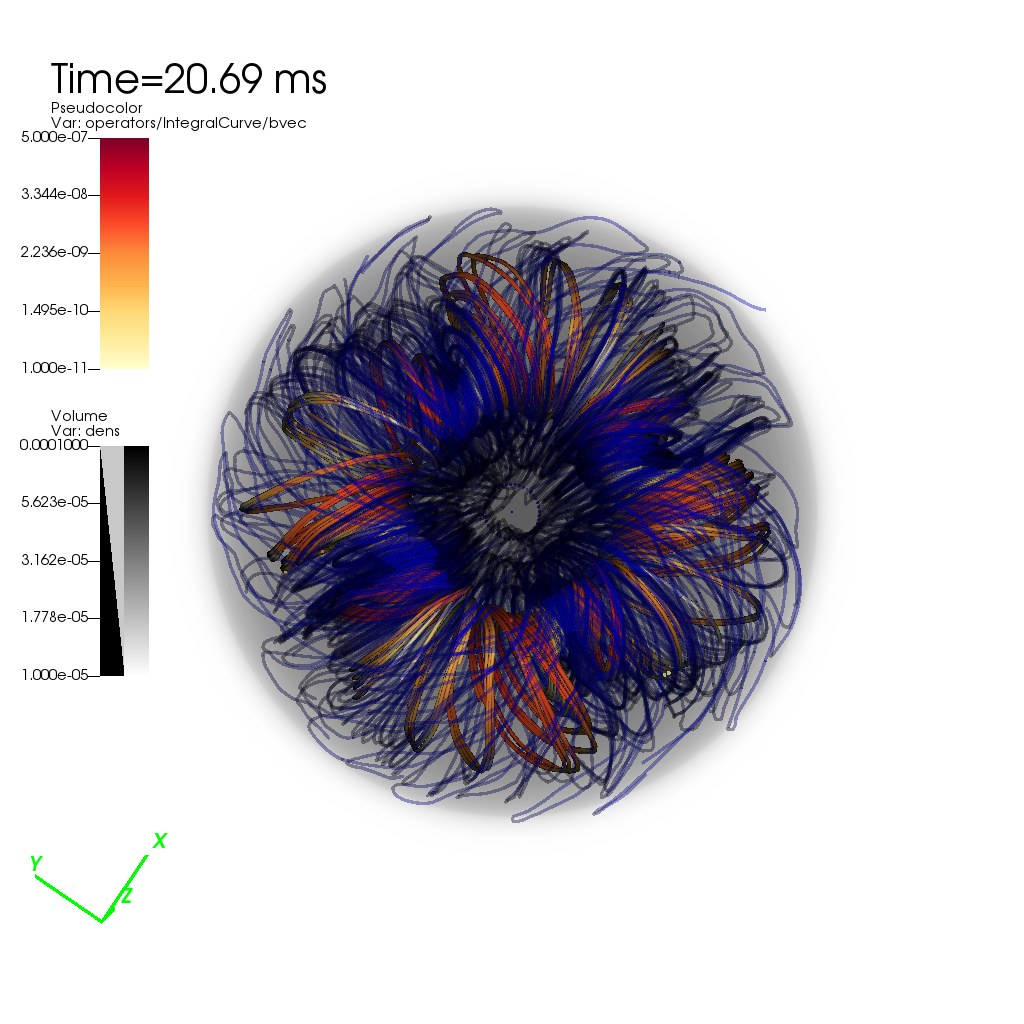} &
 \includegraphics[width=0.25\textwidth]{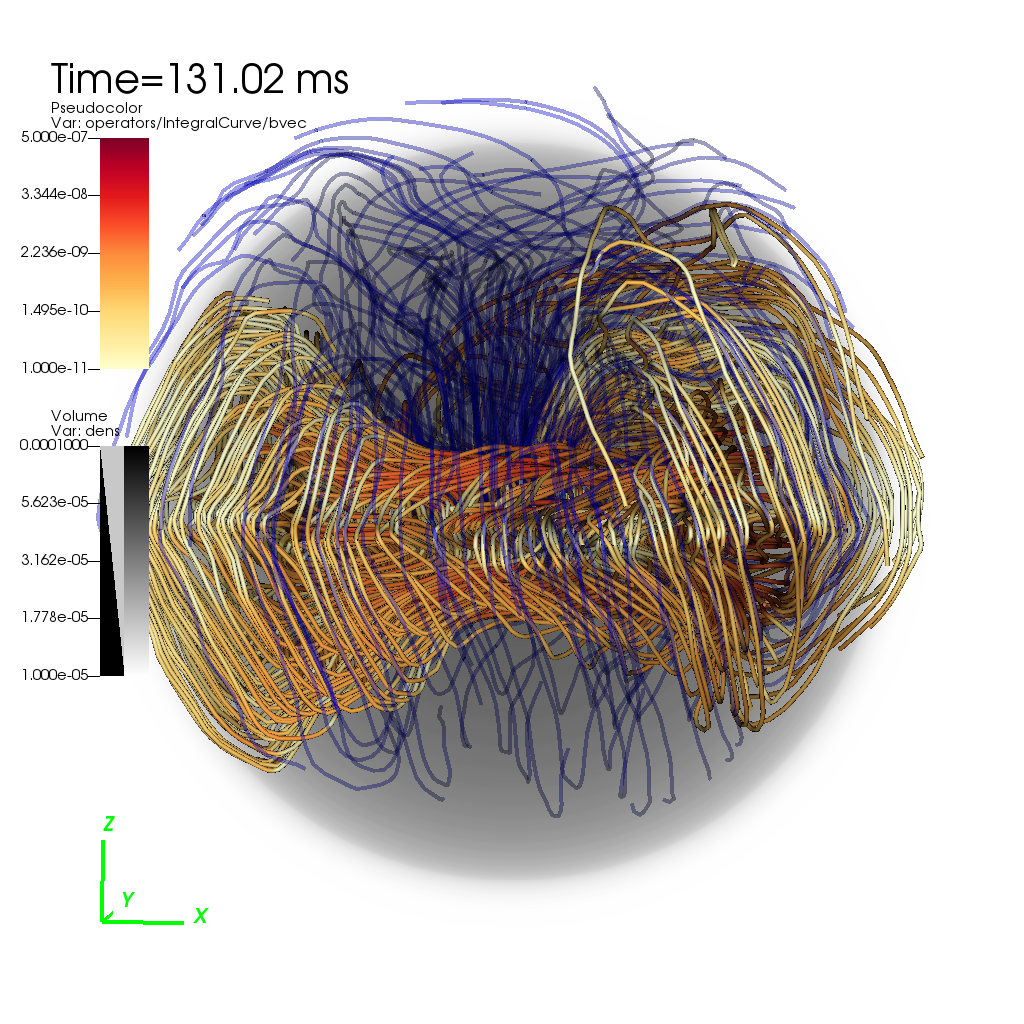} \\

 \includegraphics[width=0.25\textwidth]{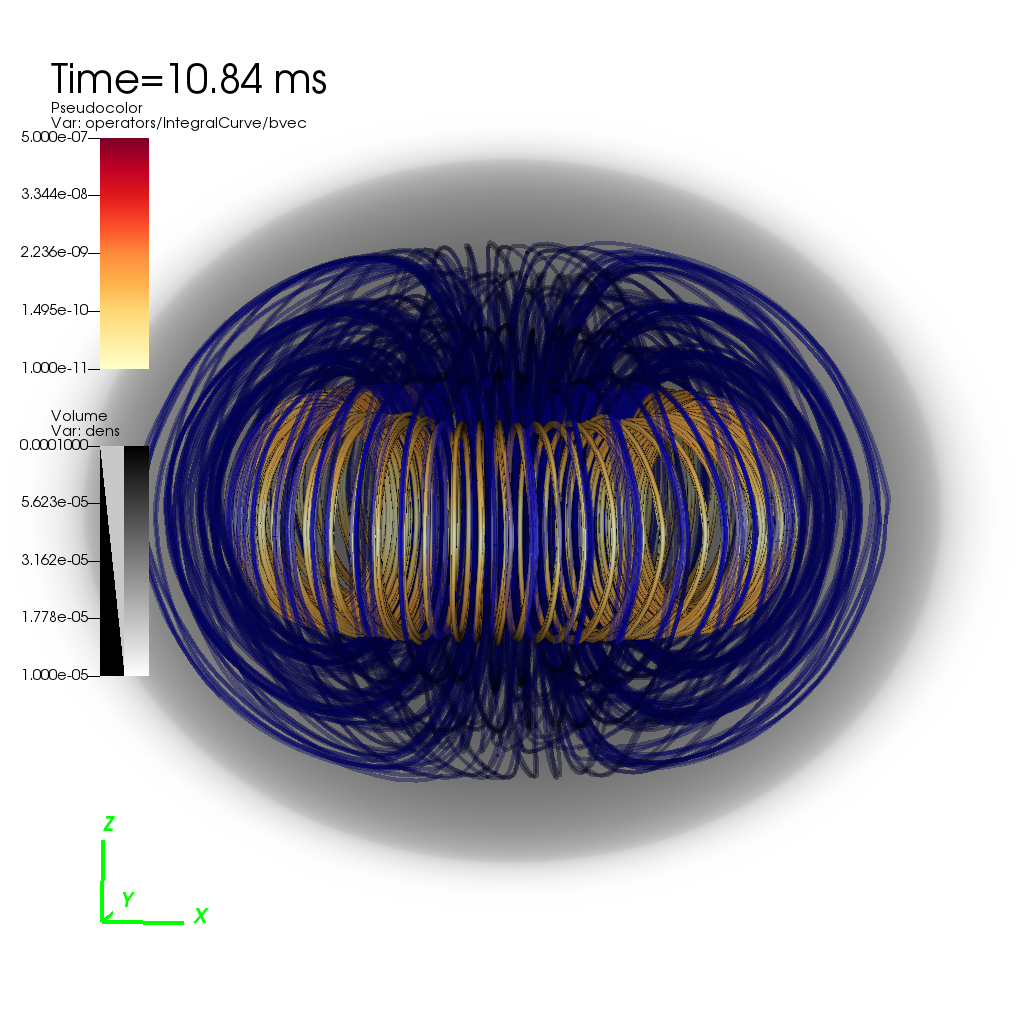} &
 \includegraphics[width=0.25\textwidth]{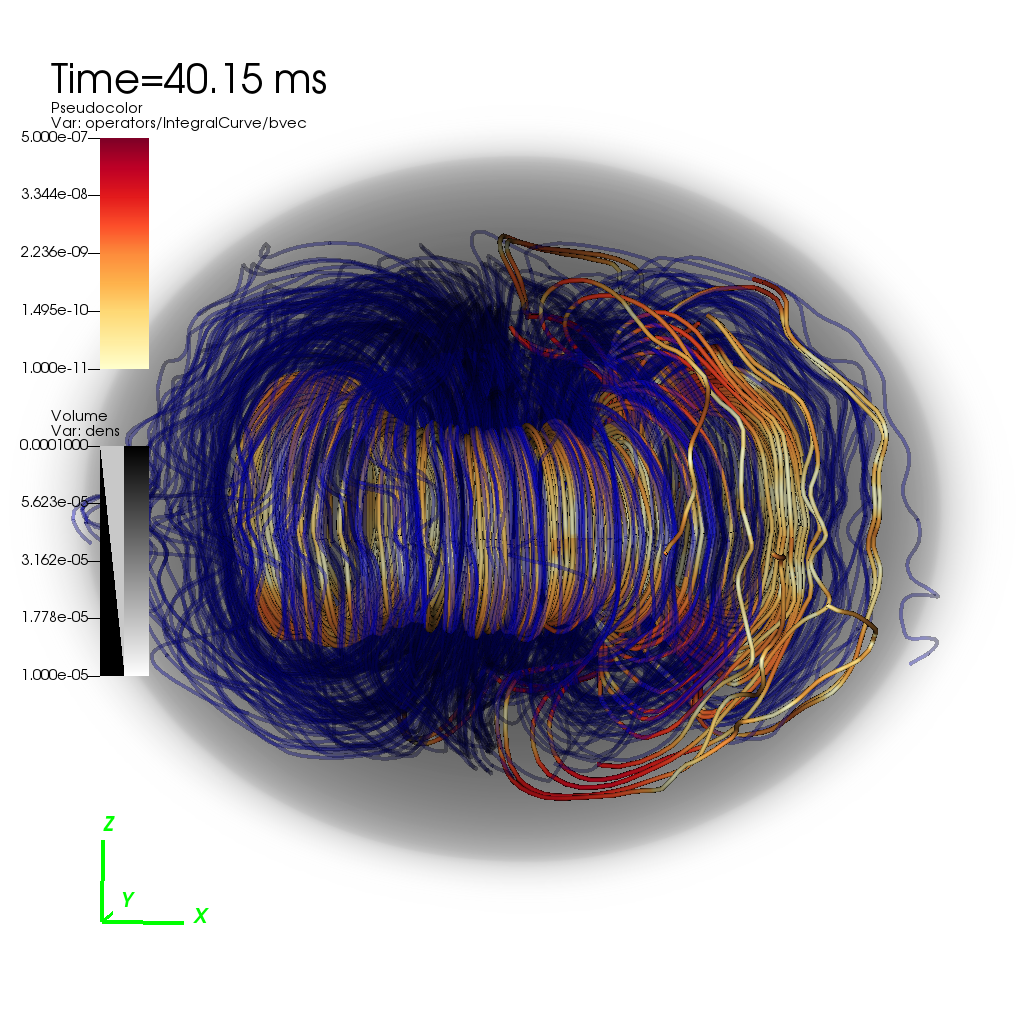} &
 \includegraphics[width=0.25\textwidth]{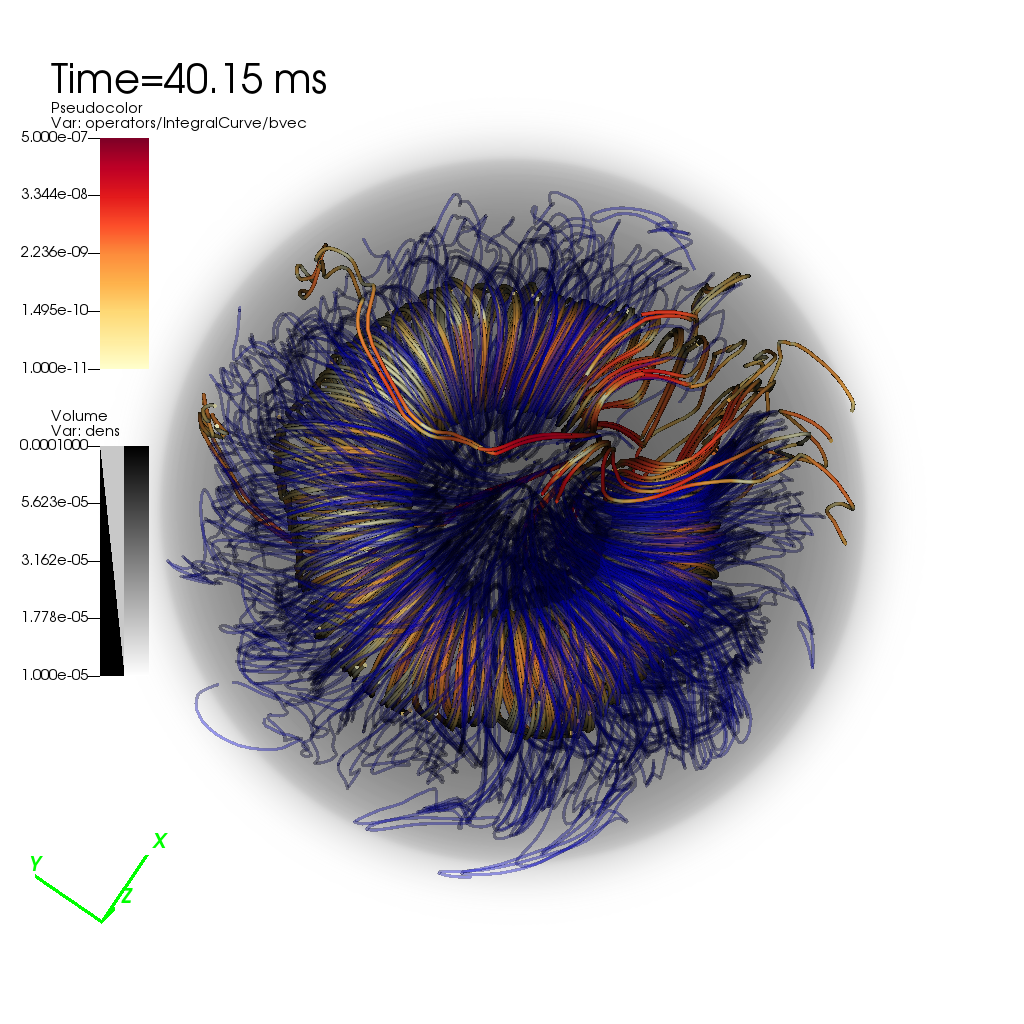} &
 \includegraphics[width=0.25\textwidth]{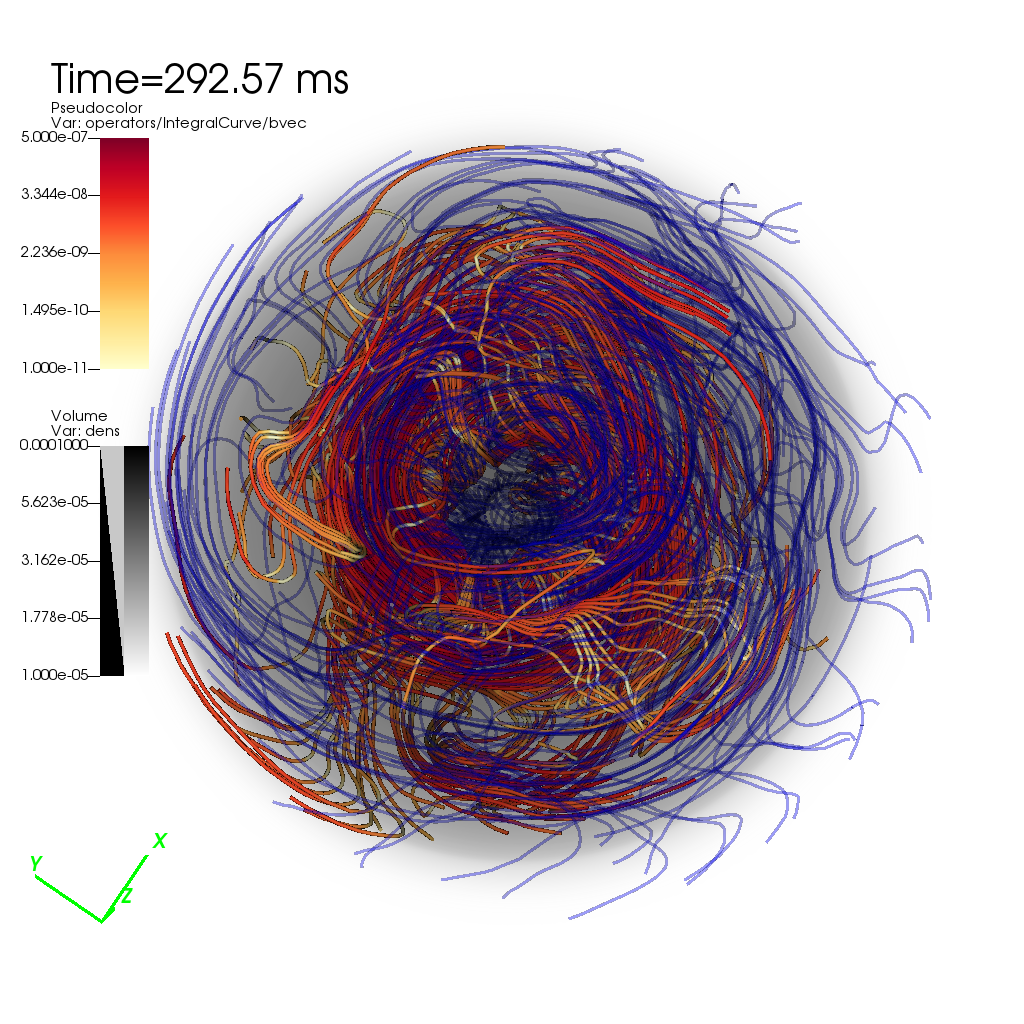} \\
 \end{tabular}
 \caption{Magnetic field lines for two models at four times. Top row:
R$_3$B$_1$, ${\rm Le} = 1.13$. Bottom row: AU$_3$, ${\rm Le} = 0.13$.}
 \label{fig:render}
 \end{figure*}

Figure~\ref{fig:render} shows magnetic field lines for two models at four
times. Lines that close within meridional planes trace the poloidal field,
lines that close azimuthally trace the wound field, and the colour gives the
field strength on a scale common to every panel.

Both models begin from the same dipolar poloidal configuration and their early
evolution is the same. A purely poloidal field is unstable to a kink-type
instability \citep{Markey:1973a}, and the initially smooth poloidal loops are
bent and displaced. Differential rotation drags the field lines in the
azimuthal direction and builds an azimuthal component, so that the lines no
longer lie in flat meridional planes (first column). Sections of each loop are
drawn outward and sheared sideways at the same time, and the field lines begin
to wrap horizontally about the rotation axis. This wrapping is the generation
of the toroidal field out of the poloidal one.

As the evolution proceeds, variations develop in the cross-sectional area of
the flux tubes, the signature of the sausage or varicose mode. These are
visible in the second column at $t \simeq 20$~ms for R$_3$B$_1$ and at
$t \simeq 40$~ms for AU$_3$B$_1$. The saturation of this mode is followed by
that of the kink mode, whose displacements lie perpendicular to the
gravitational field.

The rightmost column shows each star near the end of its evolution. In
R$_3$B$_1$ most field lines still close through meridional circuits and the
toroidal component is weak, while in AU$_3$B$_1$ most lines wrap about the
rotation axis in a configuration dominated by the toroidal field. The
following section establishes the same distinction quantitatively, through the
energy and mode decomposition of the field components.

\begin{figure*}
    \centering
    \includegraphics[width=\textwidth]{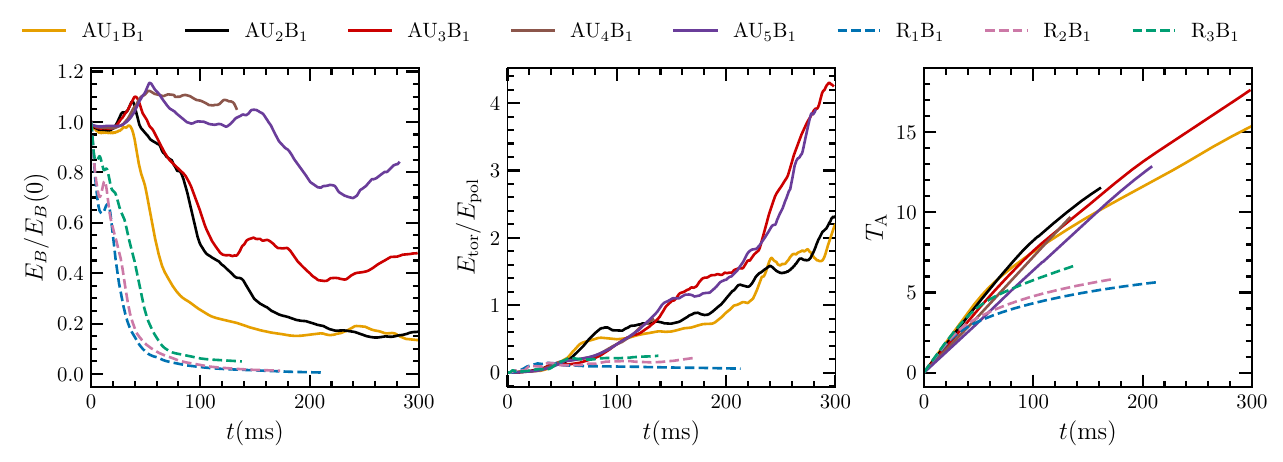}
    \caption{Time evolution of total magnetic energy (left panel), ratio of toroidal and poloidal magnetic energy (middle panel) and cumulative Alfven time (right panel). The rotation dominated $\Le<1$ models are plotted with solid lines and magnetically dominated models $Le>1$ are shown with dashed lines .}
    \label{fig:bmag_tcum_gr}
\end{figure*}

\subsubsection{Energetics}
\label{sec:energetics}
Figure~\ref{fig:bmag_tcum_gr} shows the magnetic energy evolution for
the $\rm B_1$ series. The left panel shows the total magnetic energy
$E_{\rm B}$ (Eq.~\ref{eq:ebtot}) normalised by its initial value
$E_{\rm B}(0)$, the middle panel shows the ratio of toroidal to
poloidal energy $E_{\rm tor}/E_{\rm pol}$, and the right panel shows
the cumulative \alfven crossing time $T_A$.

The slowly rotating models \sobo -- \sthbo, characterised by $\Le=5.22-1.13$, all lose magnetic energy rapidly, with the \alfven
time increasing steeply and $T_A$ saturating early. Their behaviour
is qualitatively similar to that of the non-rotating model $\rm AU_0$
(see Appendix \ref{sec:tovstar}), with all models losing more than $90$\% of their
magnetic energy by the end of the simulation. The toroidal-to-poloidal
energy ratio varies across this group: \sobo retains the weakest
toroidal component at ${\sim}6$\%, while \sthbo reaches up to
${\sim}25$\%, reflecting a trend of increasing toroidal fraction with
decreasing $\Le$ even within the magnetically dominated regime.

All models of AU sequence with $\rm B_1$ field strength have rotation periods
shorter than the \alfven timescale ($\Le < 1$), placing them in the regime where rotation can influence 
magnetic field before its decays due to instabilities and producing qualitatively different
evolution from the $R$ models. Model \aobo exhibits a plateau
phase lasting ${\sim}4$-$5\,T_A$, during which the magnetic energy
is retained while rotation suppresses the onset of the instability,
before a phase of gradual energy loss sets in, with the model
retaining up to $20$\% of its initial energy. By the end of
the simulation the toroidal energy is approximately twice the poloidal
energy. With increasing rotation rate through models \atbo and beyond,
the toroidal field is progressively amplified and a larger fraction
of the total magnetic energy is retained. The intermittent growth of
magnetic energy, driven by the transfer of energy from the rotating
fluid to the magnetic field, becomes increasingly prominent for the
faster rotating models. \\

\begin{figure*}
    \centering
    \includegraphics[width=\textwidth]{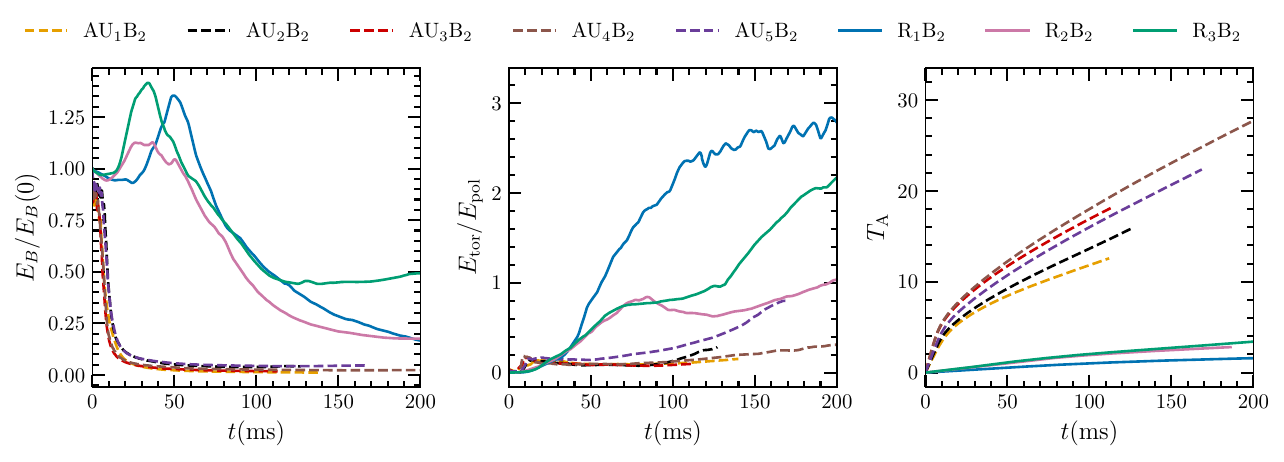}
    \caption{Same as \ref{fig:bmag_tcum_gr} for magnetic field strength $\rm B_2$.}
    \label{fig:bmag2_tcum_gr}
\end{figure*}

The $\rm B_2$ series is designed to probe the $\Le = 1$ transition
directly by scaling the field strength of each $\rm B_1$ model across
the boundary. The field is reduced for the slowly rotating $\rm R$
models to bring the \alfven timescale closer to the rotation period,
and strengthened for the fast-rotating $\rm AU$ models to bring it
below the rotation period.

Figure~\ref{fig:bmag2_tcum_gr} shows the resulting energy evolution.
For the $\rm R$-$\rm B_2$ models, the longer \alfven timescale delays
the instability onset and allows rotation to influence the field
structure before significant losses occur, producing evolution
qualitatively similar to the rotationally dominated $\rm AU$-$\rm B_1$
models. Magnetic energy grows transiently up to ${\sim}50$\,ms before
decaying, and the toroidal component is substantially amplified:
$E_{\rm tor}/E_{\rm pol}$ in \sobt reaches ${\sim}3$, demonstrating
that a strong internal toroidal field can develop even in slowly
rotating stars when the field strength is sufficiently low.

In contrast, the fast-rotating $\rm B_2$ models now recover magnetically
dominated behaviour, with rapid energy loss and a weak toroidal
component. Despite the fast decay, the initially short \alfven
timescale means these models still accumulate $10$--$15$ cumulative
\alfven crossing periods $T_A$ within the simulation duration.

\subsubsection{Poloidal and toroidal mode content}
\label{sec:lm_maps}

\begin{figure*}
\includegraphics[width=\textwidth]{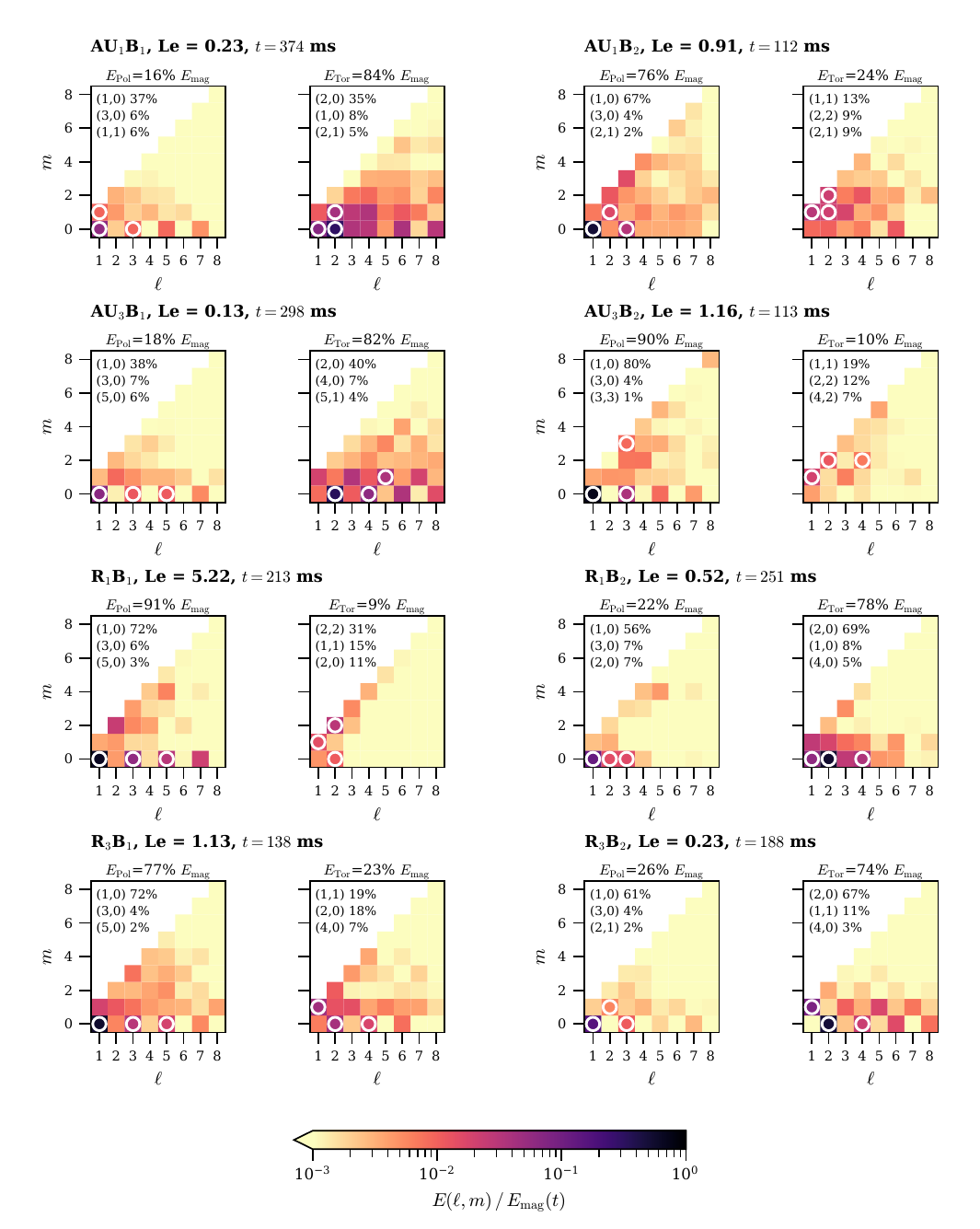}
\caption{Distribution of magnetic energy over degree $\ell$ and order
$m$ for representative models, ordered by Lehnert number. Each pair of panels gives the
poloidal and toroidal components of one model, with the fraction of the total
magnetic energy carried by that component above each panel and the three
largest modes listed within it, circled on the map.}
\label{fig:lm_maps}
\end{figure*}

To identify which modes hold the field energy we decompose the magnetic field
into vector spherical harmonics following \citet{Li:2026} and distribute the energy of the poloidal and
toroidal components jointly over degree $\ell$ and order $m$. Energies are normalised
to the total magnetic energy at the same instant and evaluated at the final
time of each evolution.

Figure~\ref{fig:lm_maps} shows the result for eight models spanning Lehnert
numbers from $0.13$ to $5.22$. For ${\rm Le} \leq 0.52$ the toroidal component holds
between $74\%$ and $84\%$ of the magnetic energy; for ${\rm Le} \geq
0.91$ it holds between $9\%$ and $24\%$. The poloidal field has the same structure in every model. It is dominated by $(1,0)$,
holding between $37\%$ and $80\%$ of the poloidal energy, with $(3,0)$
second in all eight cases. The dipolar poloidal structure therefore survives
across the whole range of Lehnert number, and the regimes are distinguished by
the toroidal component alone.

For rotation dominated models the dominant toroidal mode is $(2,0)$ in every model,
holding between $35\%$ and $69\%$ of the toroidal energy, with $(4,0)$ and
other axisymmetric modes subdominant. For magnetically dominated models, the dominant toroidal mode is $(1,1)$ or $(2,2)$ in every model, holding $13\%$ to $31\%$, and the toroidal energy lies along the
$\ell \approx m$ ridge. The axisymmetry of the wound
configuration has been destroyed, and what remains is the saturated state of
the instability. The model closest to the threshold from above, R$_3$B$_1$ at
${\rm Le} = 1.13$, is intermediate in this respect: its leading toroidal modes
are $(1,1)$ at $19\%$ and $(2,0)$ at $18\%$, so the wound
component and the instability carry comparable energy, as expected for a
configuration at the transition.

The two regimes are separated quantitatively by where the toroidal energy sits
in the $(\ell,m)$ plane. We measure the fraction of toroidal energy in modes
with $|\ell - m| \leq 1$, which lie on or next to the sectoral modes ($\ell = m$). 
This fraction is $45\%$ to $73\%$ in the high-Le models and
$8\%$ to $14\%$ in the low-Le ones, with no overlap. Sectoral modes are confined
near the equator, so the surviving high-Le field is equatorially localised and
non-axisymmetric while the low-Le field is not.

In the rapidly rotating AU$_1$B$_1$ and
AU$_3$B$_1$ models, about $60\%$ of the toroidal energy lies in $m = 0$, and
this axisymmetric energy is spread over many $\ell$, with modes up to
$\ell \approx 10$--$12$ needed to account for $90\%$ of it. Slowly
rotating R$_1$B$_2$ and R$_3$B$_2$ models, which reach comparable Lehnert
numbers through a weaker field, are more axisymmetric, with $71\%$--$86\%$ of
the toroidal energy at $m = 0$. This energy is also confined to lower $\ell$,
with $90\%$ of it in modes below $\ell = 4$. In both cases the toroidal energy
spans many $\ell$ while remaining at low $m$.

\subsubsection{Mode decomposition of the toroidal field}
\label{sec:modes}

\begin{figure*}
\includegraphics[width=\textwidth]{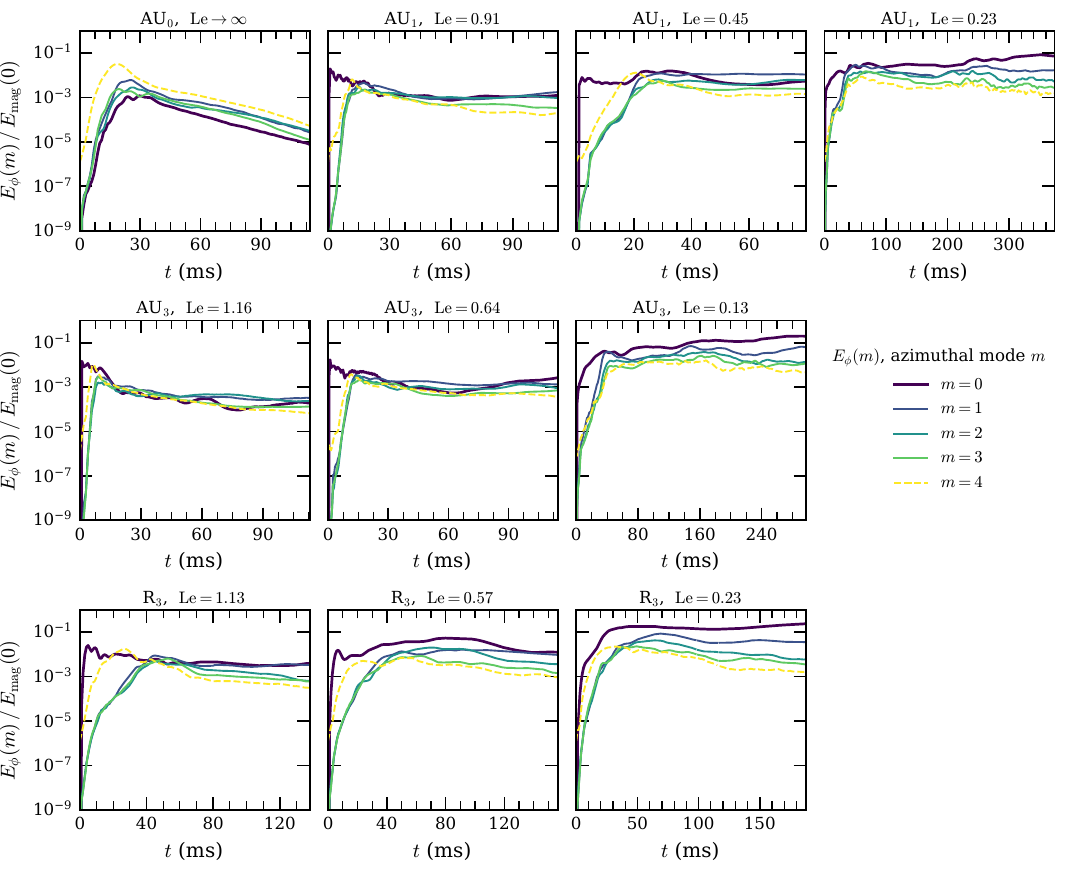}
\caption{Energy in the azimuthal field component by azimuthal order $m$,
normalised to the initial magnetic energy, for different rotation sequences at
several field strengths and for the non-rotating model AU$_0$.}
\label{fig:mode_evolution}
\end{figure*}

The maps in Figure~\ref{fig:lm_maps} describe the configurations reached at
the end of each evolution. To track how these states develop we decompose the
energy of the azimuthal field component into azimuthal modes $m$ and follow the evolution of these modes
in time. Figure~\ref{fig:mode_evolution} shows the result for three rotation
sequences, each at several field strengths and therefore several Lehnert
numbers, together with the non-rotating model AU$_0$. Energies are normalised
to the initial magnetic energy. Panels are
ordered by decreasing Lehnert number within each sequence. 

We also include the non-rotating model that isolates the role of the winding. 
In AU$_0$ the axisymmetric mode is the weakest of those shown throughout the evolution,
lying below $m = 1$ to $m = 4$ at all times, and every mode decays after
$t \approx 20$~ms. With no differential
rotation there is no $\Omega$ effect and no axisymmetric toroidal field is
generated; the toroidal energy that appears comes from the instability acting
on the initial poloidal field, and with nothing to sustain it the field decays
away. \citet{Cook:2025zzy} studied this model in the Cowling approximation at
much higher resolution, reaching $\sim 29$~m. The growth of different modes in 
our dynamical-spacetime evolution is consistent with their results.

In the rotating models the axisymmetric component appears immediately, 
and the non-axisymmetric modes
then grow from the numerical seed set by truncation error over several orders of magnitude. 
The models are distinguished by whether that growth consumes the
axisymmetric reservoir. For ${\rm Le} \gtrsim 1$ the reservoir is depleted.
In AU$_1$ at ${\rm Le} = 0.91$, AU$_3$ at $1.16$ and R$_3$ at $1.13$ the
$m = 0$ energy falls by one to two orders of magnitude from its early peak
and ends at or below the non-axisymmetric modes. For
${\rm Le} \lesssim 0.25$ the reservoir survives instead. In AU$_1$ at
$0.23$, AU$_3$ at $0.13$ and R$_3$ at $0.23$ the axisymmetric mode grows to
between $10^{-1}$ and $2 \times 10^{-1}$ of the initial magnetic energy and
remains a decade above every other mode for the remainder of the evolution.
The intermediate models, AU$_1$ at $0.45$ and AU$_3$ at $0.64$, end with
$m = 0$ and $m = 1$ comparable.

The AU$_1$ model at ${\rm Le} = 0.91$ shows the instability most directly. The
$m = 1$ mode overtakes $m = 0$ between $t \approx 15$ and $20$~ms, which is the
spectral signature of the kink mode acting on the wound field, and $(1,1)$ is
the dominant toroidal mode in this model's final configuration
(Fig.~\ref{fig:lm_maps}). The transient in the mode evolution and the end state
therefore identify the same instability.

\subsubsection{Magnetic helicity evolution}
\label{sec:helicity}

\begin{figure*}[t]
    \centering
    \includegraphics[width=\textwidth]{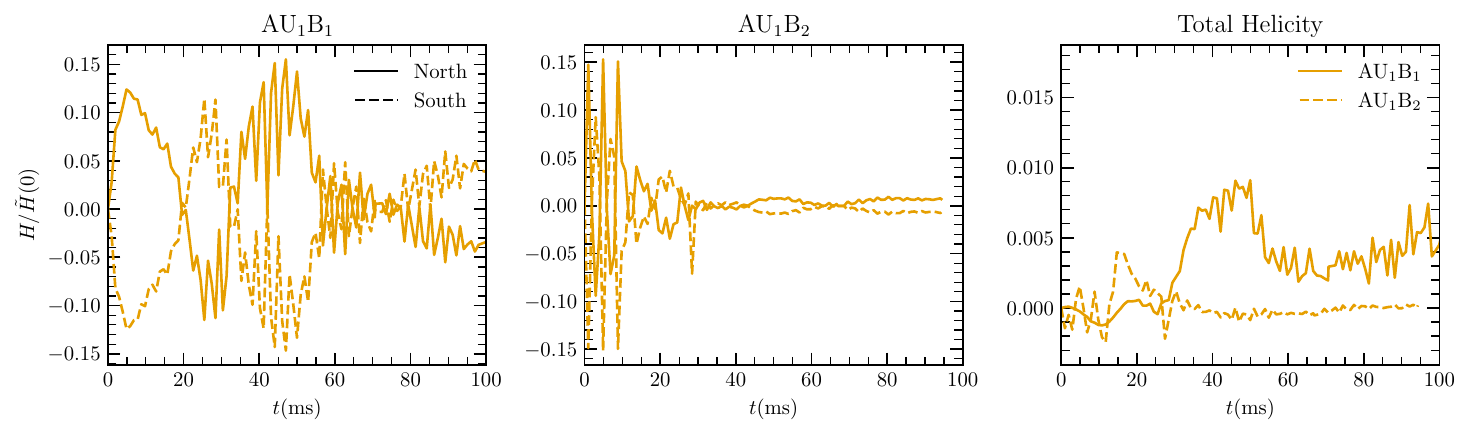}
\caption{Magnetic helicity evolution for the model
AU$_1$, computed from the high-resolution $115$\,m runs. Left and
middle panels show the hemispheric helicity (solid: northern
hemisphere; dashed: southern hemisphere), normalised by
$\tilde{H}(0)$, for the rotationally dominated model AU$_1$B$_1$  
and the magnetically dominated model AU$_1$B$_2$, respectively. The right panel shows the total helicity
for both models.}
    \label{fig:au1_helicity}
\end{figure*}

To probe the topological reorganisation of the field, we compute the
magnetic helicity, decomposed into contributions from the northern and
southern hemispheres. As a representative case for two different regimes we present the results for the AU$_1$ model. The results, computed from the
high-resolution $115$\,m runs, are shown in
Figure~\ref{fig:au1_helicity}, with hemispheric helicity in the left
and middle panels and the total helicity in the right panel.

Since the initial field is purely poloidal the system begins with zero
helicity. In the rotationally dominated model AU$_1$B$_1$ (left panel) the
hemispheric contributions develop immediately with opposite signs, positive
in the north and negative in the south over the first ${\sim}20$\,ms, so that
they largely cancel in the total. During this phase the shear twists the poloidal field into a
toroidal component of opposite handedness in the two hemispheres, reflecting
the mirror symmetry of the rotation profile about the equator. Once the kink
instability sets in the hemispheric helicities oscillate and
change sign repeatedly.

In the magnetically dominated model AU$_1$B$_2$ (middle panel) the
hemispheric helicity shows a strong transient over the first
${\sim}10$--$15$\,ms before damping, and both
hemispheres have relaxed to near-zero values, as the field settles into
a low-helicity quasi-equilibrium.

The total helicity (right panel) is more than an order of magnitude smaller
than the hemispheric contributions, consistent with their near-cancellation.
In the rotationally dominated case a small but distinctly non-zero net
helicity develops around the onset of the instability, rising
upto $t \sim 50$\,ms and persisting at $3$--$5 \times
10^{-3}$ to the end of the simulation. This reflects the breaking of the
exact north--south symmetry by the non-axisymmetric kink instability, and its
generation is necessarily non-ideal, through the (numerical) reconnection that
accompanies the instability. Once established, however, the net helicity
decays on a timescale long compared with that of the magnetic energy
~\cite{Taylor:1974PhRvL..33.1139T,Taylor:1986RvMP...58..741T}, so the field relaxes toward a minimum-energy
state at approximately fixed helicity. This is the mechanism underlying the
long-lived twisted-torus configuration characteristic of the rotationally
dominated regime. In the magnetically dominated case the net helicity remains
negligible throughout, consistent with the rapid relaxation of the field and
the absence of a sustained, helically constrained configuration.

\subsubsection{Magnetic energy spectra}
\label{sec:turb}
\begin{figure*}
    \centering
    \includegraphics[width=\textwidth]{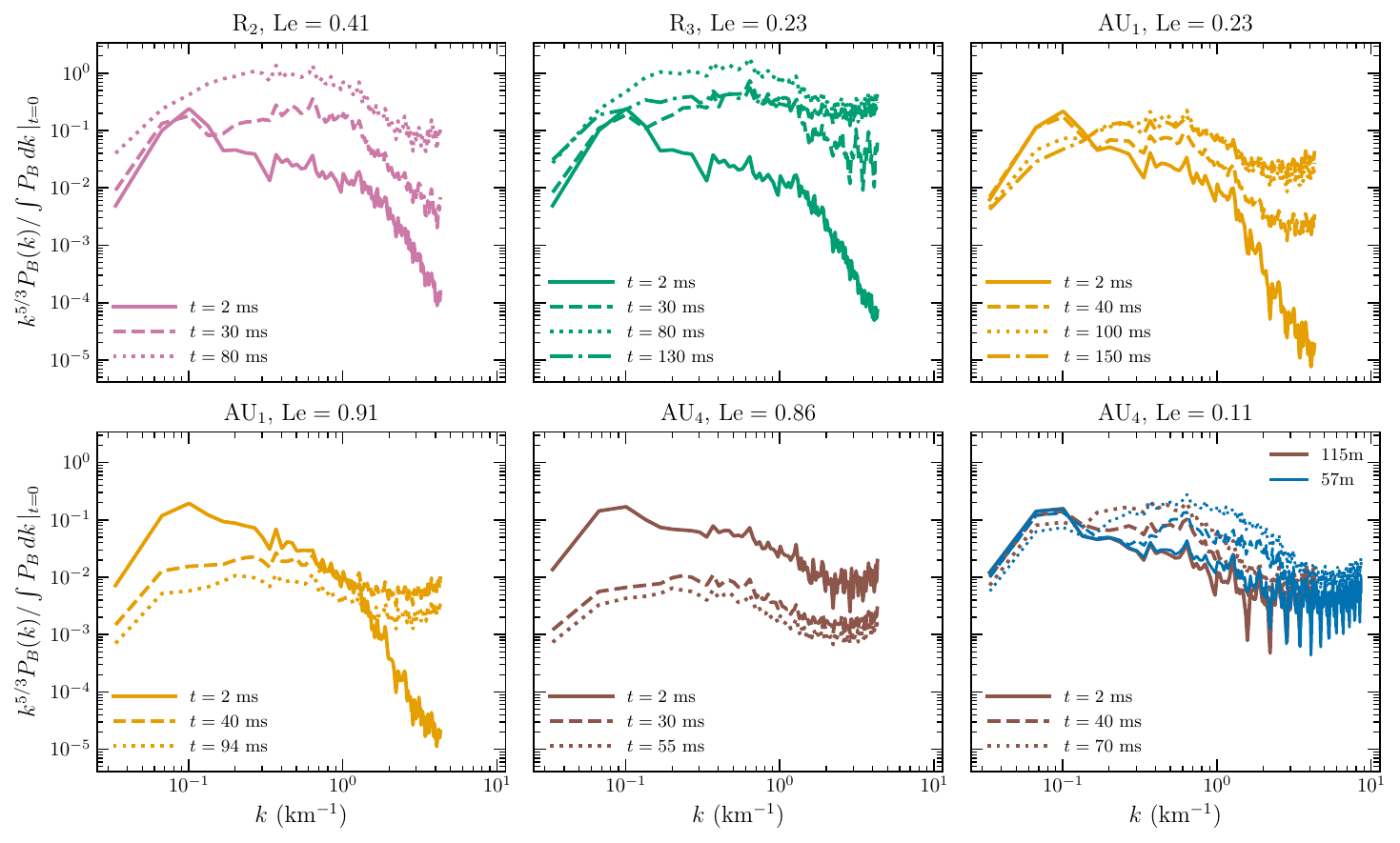}
    \caption{Compensated magnetic power spectra $k^{5/3}P(k)$ at different times
from the high-resolution $115$~m runs, normalised by the total magnetic
energy at $t = 0$, for models characterised by their Lehnert numbers.}
    \label{fig:spec_comp}
\end{figure*}

\label{sec:spectra}

To characterise the spatial scale-dependent evolution of the magnetic field
in the two regimes, we compute the power spectrum $P_B(k)$ of the magnetic field within the
stellar interior, following \citet{Cook:2025zzy}. Results are shown at different times for six models spanning Lehnert numbers from $0.11$ to $0.91$ in Figure~\ref{fig:spec_comp}. The spectra are
computed from the high-resolution $115$\,m runs, which better resolve
the small-scale structure of the field. \\
For all the models, the spectrum at
early times ($t = 2$\,ms) is dominated by large-scale power at low
$k$, reflecting the initial large-scale poloidal configuration. As
the simulation progresses, power is redistributed toward smaller
scales and a flatter region appears in the spectrum between
$k \simeq 0.2$\,km$^{-1}$ and $k \simeq 1$\,km$^{-1}$ for all the models. 

The slowly rotating but rotationally dominated models $\rm {R_2}\,\Le=0.41$
($P = 20$\,ms) and $\rm {R_3}\,\Le=0.23$ ($P = 10$\,ms) show that
power grows progressively at all scales as differential winding builds up toroidal
structure, with the spectral peak shifting toward higher $k$ with
time. 

In model \aobo, the large-scale spectral power decreases
with time as the Tayler instability disrupts the initial large-scale
poloidal configuration, while power grows at intermediate and small
scales. In $\rm R_3$ the spectrum turns over after $t \simeq 80$~ms, with the peak
falling by a factor of about three by $130$~ms as the instability begins to
disrupt the wound-up structure.   

The models at higher Lehnert number behave differently. The spectral peak
collapses, falling roughly by an order of magnitude between $t = 2$~ms and the end
of the evolution. This loss is confined to the large scales for $\rm {AU_1}\,\Le=0.91$, over the same interval
the amplitude near $k = 2$\,km$^{-1}$ rises from $3 \times 10^{-4}$ to $3 \times 10^{-3}$, while in $\rm {AU_4}\,\Le=0.86$ power is lost at all scales. 
We also show the spectrum of model $\rm{AU_4}\,\Le=0.11$ at a resolution of
$57$~m. The flat region of the compensated spectrum extends further in $k$
at $57$~m than at $115$~m, as expected once the small-scale features are better
resolved and numerical dissipation sets in at higher $k$
\citep{Cook:2025zzy,Cook:2026tum}.

\subsection{Comparison with the Cowling approximation}
\label{sec:cowling}
\begin{figure*}[t]
    \centering
    \includegraphics[width=\textwidth]{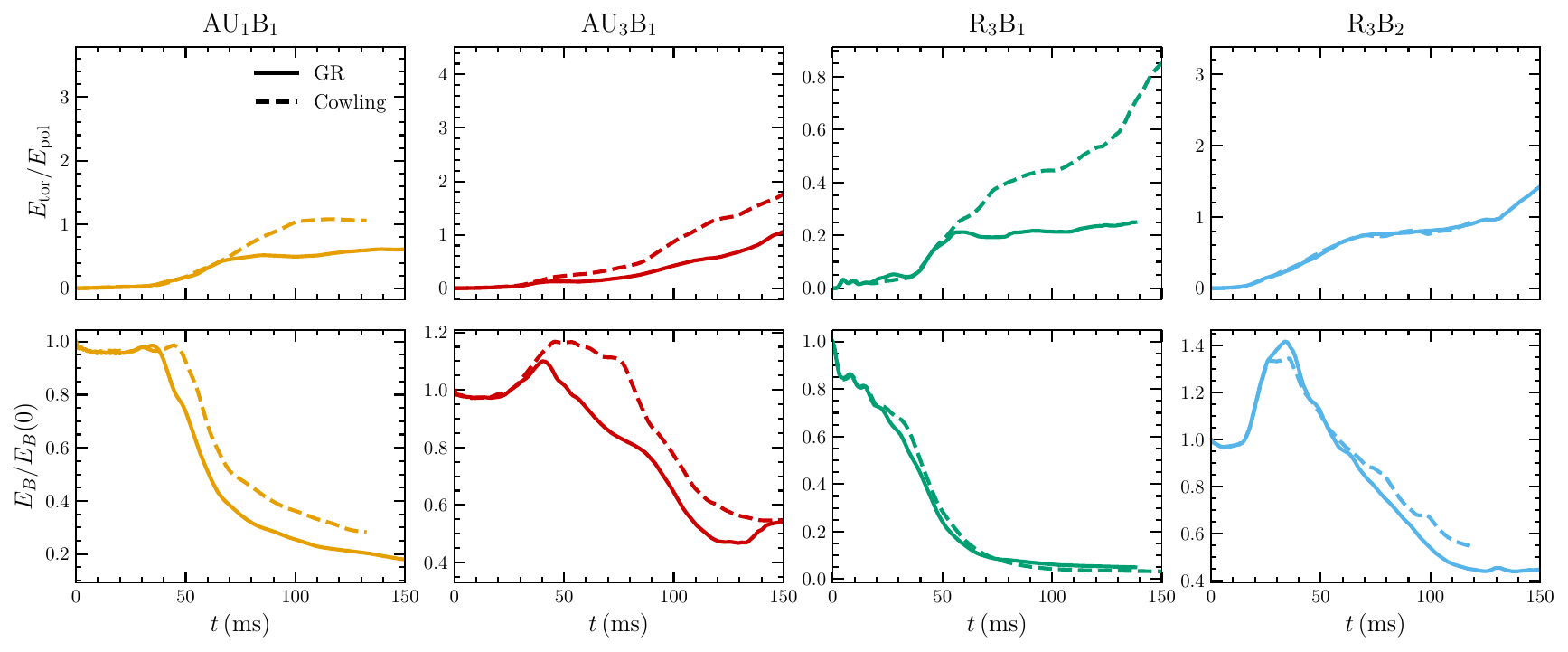}
    \caption{Comparison of GR (solid) and Cowling approximation (dashed)
runs for four representative models. Top row: ratio of toroidal to poloidal magnetic
energy $E_{\rm tor}/E_{\rm pol}$. Bottom row: total magnetic energy
normalised by its initial value $E_{\rm B}/E_{\rm B}(0)$.}
    \label{fig:compare_cowling}
\end{figure*}

We now assess the impact of the Cowling approximation in which the
spacetime metric is held fixed and only the matter and electromagnetic
fields are evolved by comparing it directly with our fully dynamical
GR runs for four representative models spanning both slow and fast rotation regimes. The
results are shown in Figure~\ref{fig:compare_cowling}, where solid and dashed
lines correspond to GR and Cowling runs respectively.

The overall qualitative behaviour is preserved across the two
treatments as both GR and Cowling runs correctly identify the same
evolutionary regime for each model, with magnetically dominated models
losing the majority of their magnetic energy and rotationally dominated
models retaining a significant fraction. The Cowling approximation
therefore captures the overall dynamics of the regime transition and
reproduces the correct physical picture at the qualitative level.

However we can clearly see the quantitative differences. In the rotationally
dominated models \aobo and \athbo, the Cowling approximation  
overestimates the retained magnetic energy and the
toroidal-to-poloidal energy ratio compared to the GR runs.
This suggests that the dynamical spacetime,
by allowing the metric to respond to the redistributed magnetic
stresses, provides an additional channel for energy dissipation that
is absent in the Cowling approximation, leading to more efficient
field decay in the GR runs.

In the slowly rotating model \sthbo, the two
treatments agree closely at early times but diverge at late times,
with the Cowling approximation again producing a stronger toroidal
component. In \sthbo, the Cowling run reaches $E_{\rm tor}/E_{\rm
pol} \sim 0.85$ compared to only ${\sim}0.25$ in GR, despite both
models losing nearly all of their magnetic energy. In \sthbt which has the weaker field strength in comparison to \sthbo we observe a fair agreement for the later stages as well. The transient energy growth phase is well reproduced by both treatments,
but the Cowling run retains more energy, both runs reach a similar toroidal fraction by 150\,ms.
Among these models, \sthbt lies closest to the non-rotating limit examined by
\citet{Capobianco:2026}, who also find that the Cowling approximation captures
the qualitative development of the early instability, provided the magnetic
energy density stays low enough that a fixed metric still represents its geometry
adequately.

\subsection{Stellar pulsations}
\label{sec:qnm}

\begin{figure*}[t]
    \centering
    \includegraphics[width=\textwidth]{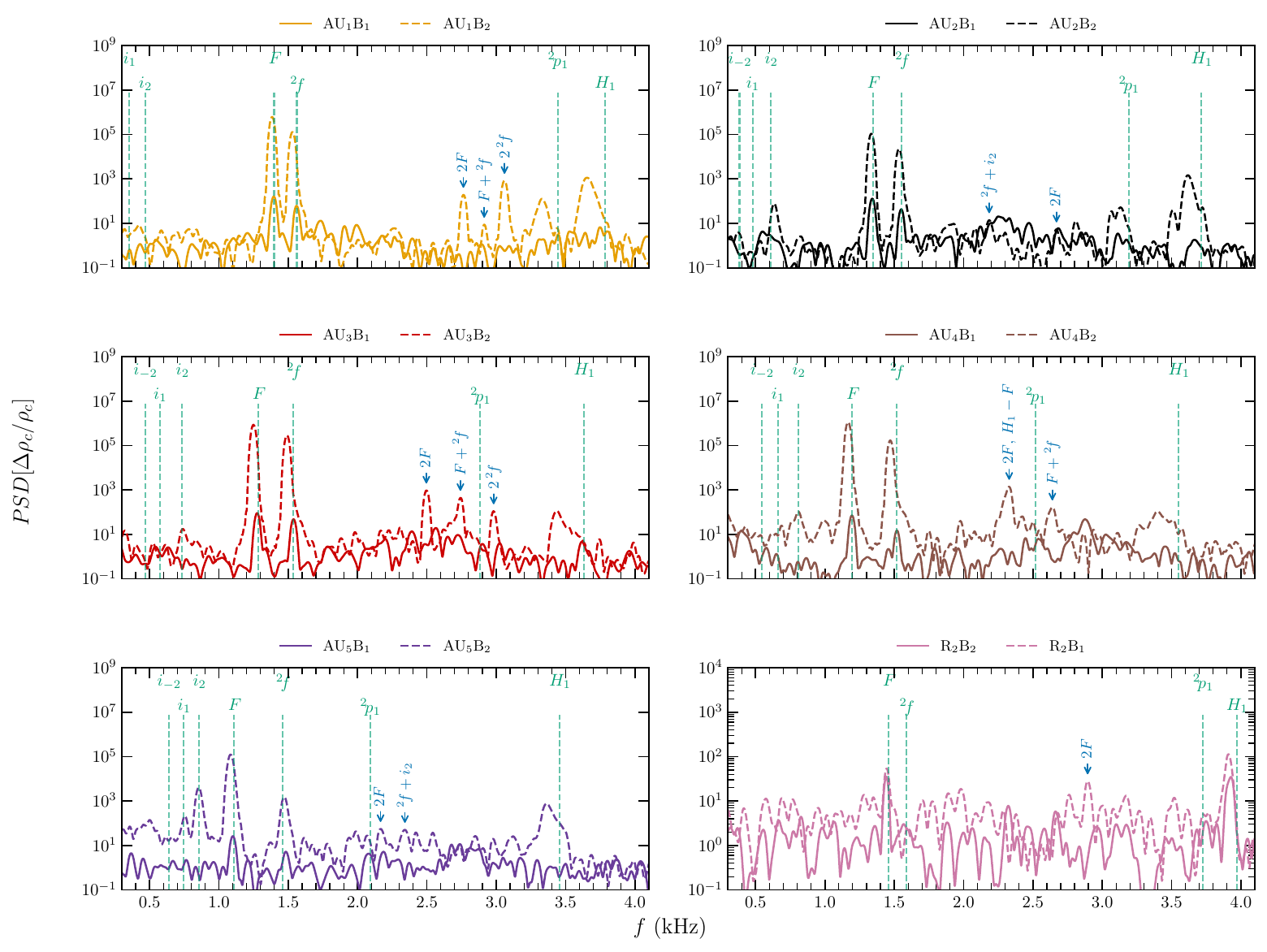}
    \caption{Power spectral density (PSD) of the maximum central
rest-mass density perturbation $\Delta\rho/\rho_0$ for models
spanning both regimes. Solid lines are rotationally dominated models;
dashed lines are magnetically dominated counterparts.}	
    \label{fig:psd}
\end{figure*}

\begin{figure}[t]
    \centering
    \includegraphics[width=\columnwidth]{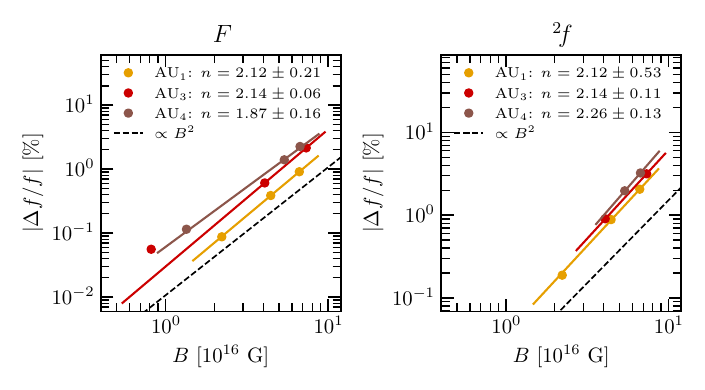}
    \caption{Fractional shift of the $F$ (left) and ${}^2\!f$ (right) mode
frequencies with magnetic field strength, for three rotation sequences.
$\Delta f/f$ is measured relative to the unmagnetised model of the same
sequence.}	
    \label{fig:magnetic_shift}
\end{figure}

The magnetic field instabilities couple to the fluid
and can excite oscillation modes of the neutron star. Oscillations of
magnetised stars have been studied extensively, but almost always with the
spacetime held fixed or approximated. Torsional and Alfv\'en modes of
magnetars have been computed as relativistic linear perturbations in the
Cowling approximation \citep{Sotani:2007pp} and followed in
nonlinear axisymmetric simulations on a fixed background
\citep{Gabler:2012, Gabler:2013}, in both cases for non-rotating stars with an
imposed static field, while the acoustic modes of stars with purely toroidal
fields have been extracted under the conformally flat condition (CFC)
\citep{Leung:2022mvm, YipLi:2025}. 
To investigate the excited modes, we compute the power spectral density (PSD) of the maximum rest-mass density $\Delta\rho/\rho_0$, ($\rho_0 = \rho(t = 0)$, $\Delta\rho=\rho(t)-\rho_0$).\\
Figure~\ref{fig:psd} shows the PSD for different models, with vertical dashed
lines marking the frequencies of the fundamental quasi-radial ($\ell = 0$)
mode $F$ and its first overtone $H_1$, the fundamental quadrupole
($\ell = 2$) mode $^2f$ and its first overtone $^2p_1$, and three inertial
modes $i_{-2}$, $i_1$, and $i_2$. The $F$ mode frequencies are taken from
\citet{Baiotti:2008nf}, who obtained them for the same sequence in full
general relativity. The quadrupole and inertial mode frequencies are taken
from \citet{Dimmelmeier:2005zk} and are computed under the CFC. CFC frequencies of uniformly rotating stars have since been shown
to closely agree with full-GR values \citep{Baiotti:2008nf,Servignat:2025}, so
we use both sets here as reference lines for identification.\\
Figure~\ref{fig:psd} shows a clear difference in oscillation power between the magnetically dominated
(dashed) and rotationally dominated (solid) models. In all models,
the magnetically dominated runs show enhanced broadband
power compared to their rotationally dominated counterparts, with
stronger peaks at the inertial modes $i_{-2}$, $i_1$, and $i_2$,
as well as at the fundamental modes $F$ and $^2f$ and their overtones
$H_1$ and $^2p_1$. The stronger field leads to a rapid reorganisation of the magnetic field in a short timescale, 
driving stronger perturbations in the fluid density, and exciting a broad spectrum of stellar oscillation
modes. In contrast, the rotationally dominated models show weaker and fewer peaks, reflecting the suppression of
the instability by rotation and the more gradual nature
of the field evolution. \\
The stronger excitation of inertial modes in the magnetically
dominated runs is consistent with the stronger differential rotation
developed by these models at early times
(see Figure~\ref{fig:qpar}). Inertial modes are perturbations of the
angular velocity field whose restoring force is the Coriolis force,
and they are therefore directly excited by gradients in $\Omega$. In a
magnetised rotating star these modes are hybrid magneto-inertial modes,
restored by the Coriolis and Lorentz forces together, as found in the
Newtonian perturbative calculations of
\citet{Lander:2010rp}.\\
Varying the field strength at fixed rotation rate isolates the effect of the
magnetic field on the mode frequencies as shown in Fig.~\ref{fig:magnetic_shift}. For each sequence we measure $F$ and ${}^2\!f$ and express them as a fractional shift relative to the unmagnetised
model.
Both modes shift downward, with a magnitude that grows quadratically with
field strength (Fig.~\ref{fig:magnetic_shift}). Fitting $|\Delta f/f| \propto
B^{\,n}$ gives $n = 2.12 \pm 0.21$, $2.14 \pm 0.06$ and $1.87 \pm 0.16$ for
$F$ in AU$_1$, AU$_3$ and AU$_4$, and $n = 2.12 \pm 0.53$, $2.14 \pm 0.11$ and
$2.26 \pm 0.13$ for ${}^2\!f$. All six are consistent with $n = 2$, as expected
if the shift is set by the ratio of magnetic to gravitational binding energy,
$\Delta f/f \propto E_{\rm mag}/|W| \propto \langle B^2 \rangle$. \\
The shifts themselves are small. At $7 \times 10^{16}$~G, far above any field
inferred for an observed neutron star, $F$ moves by $0.9\%$ to $2.3\%$ and
${}^2\!f$ by $2.0\%$ to $3.3\%$. Extrapolating the quadratic law to
$10^{15}$~G gives $|\Delta f/f| \lesssim 7 \times 10^{-4}\%$, a
displacement of order $10$~mHz on a kilohertz mode and several orders of
magnitude below any achievable measurement. 
Additionally the magnetically dominated runs also show the peaks at combination frequencies 
due to the mode coupling. A coupling of this kind, between $H_1$ and
$^2\!f$ and present in the magnetised runs, was reported by
\citet{Capobianco:2026} for non-rotating stars evolved with the same code
and spacetime formulation. The results presented here are, to our knowledge,
the first extraction of oscillation mode frequencies from magnetised,
rotating neutron stars with a fully dynamical spacetime, and the first in
which the modes are excited by a self-consistently unstable field instead of
an imposed initial perturbation.

\subsubsection{Mode coupling}
\label{sec:coupling}
The additional spectral peaks seen in magnetically dominated runs may arise from nonlinear coupling between modes \cite{Passamonti:2007tm,Baiotti:2008nf},
or they may be independent modes whose frequencies happen to fall close to a
combination of two others. To distinguish these possibilities we test for
quadratic phase coupling using the biphase \citep{Kim:1979}, which measures whether a spectral peak at a combination 
frequency maintains a fixed phase relation to its presumed parents. A mode excited independently
carries a phase of its own, while a peak generated by quadratic coupling is
driven by the product of the parent oscillations,
\begin{equation}
\cos(2\pi f_a t + \phi_a)\,\cos(2\pi f_b t + \phi_b) \supset
\tfrac{1}{2}\cos\!\big(2\pi (f_a + f_b) t + \phi_a + \phi_b\big),
\end{equation}

We apply the test to three diagnostics extracted from each simulation: the
$\ell = 4$, $m = 0$ mass moment $Q_{40}$, the minimum lapse $\alpha_{\min}$, and
the maximum rest-mass density $\rho_{\max}$. The analysis window is divided into
segments of $10$~ms spaced every $5$~ms, so that consecutive segments overlap by
half and evaluate
the Fourier coefficient at a single prescribed frequency,
\begin{equation}
X(f) = \sum_t w(t)\, y(t)\, e^{-2\pi i f t},
\end{equation}
For each segment we compute the discrete Fourier transform
\begin{equation}
X(f) = \sum_{n} w(t_n)\, y(t_n)\, e^{-2\pi i f t_n}\,\Delta t ,
\end{equation}
where $y(t_n)$ is the diagnostic time series ($Q_{40}$, $\alpha_{\rm min}$ or $\rho_{\rm max}$) sampled at times $t_n$ with spacing $\Delta t$ within the segment, and $w(t_n)$ is a Hann window that tapers the segment ends to reduce spectral leakage. The phase at frequency $f$ is $\phi(f) = \arg X(f)$.
The parent frequencies $f_a$ and $f_b$ are measured from the power spectrum of
the full window; for model $\rm AU_3B_2$ these are $f_F = 1247.8$~Hz and
$f_{{}^2\!f} = 1488.3$~Hz. The combination frequency is then set to exactly
$f_c = f_a + f_b$. 
For each segment we form the unit phasor
\begin{equation}
e^{i\Phi} = \frac{X(f_c)\, X^*(f_a)\, X^*(f_b)}
{\left| X(f_c)\, X(f_a)\, X(f_b) \right|},
\end{equation}
The degree of phase locking is the circular resultant length over the $N$ segments,
\begin{equation}
R = \left| \frac{1}{N}\sum_{j=1}^{N} e^{i\Phi_j} \right|,
\end{equation}
which approaches unity for a fixed biphase and zero for a uniform
distribution. \\

\begin{figure*}
    \centering
    \includegraphics[width=\textwidth]{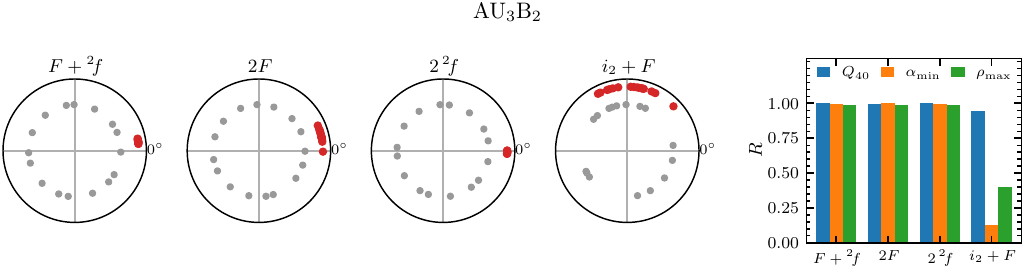}
    \includegraphics[width=\textwidth]{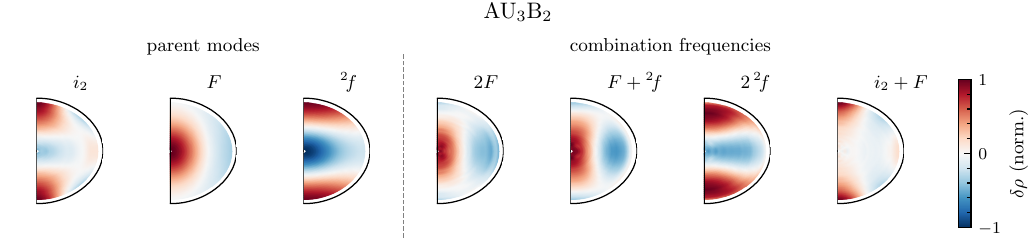}
    \caption{Top panels: Quadratic phase coupling for the four candidate combination tones in
model AU$_3$B$_2$. Left four panels show biphase $\Phi = \phi_c - \phi_a - \phi_b$
measured in each analysis segment, plotted on the unit circle, for
$F + {}^2\!f$, $2F$ and $2\,{}^2\!f$, and $i_2+F$ using $Q_{40}$. Red points are evaluated at
the combination frequency $f_c = f_a + f_b$ and cluster tightly. Grey points are the control, for
which $f_c$ is displaced by $30$~Hz; the resulting phase ramp carries the
biphase around the circle and destroys the coherence. Right panel is the circular
resultant $R$ for each tone, computed
independently from the three diagnostics $Q_{40}$, $\alpha_{\min}$ and
$\rho_{\max}$. Bottom panels show the meridional structure of the density perturbation at each identified frequency.
}	
    \label{fig:au3_biphase}
\end{figure*}

Figure~\ref{fig:au3_biphase} shows the result for AU$_3$B$_2$. For all combination frequencies
the per-segment biphases collapse onto a single value near
zero, and the resultant $R$ exceeds $0.99$ in every diagnostic. The control, in
which the combination frequency is displaced by $30$~Hz, scatters the biphase
around the circle, confirming that the coherence is specific to
$f_c = f_a + f_b$.
Three peaks oscillating independently would give biphases distributed uniformly
and $R$ consistent with zero, so these peaks are daughters of $F$ and
${}^2\!f$ and not modes in their own right.

The agreement across $Q_{40}$, $\alpha_{\min}$ and $\rho_{\max}$ confirms that
the measurement does not depend on how the oscillation is extracted from the
simulation. The one exception is $i_2 + F$. Both $\alpha_{\min}$ and
$\rho_{\max}$ are point samples taken at the stellar centre, and respond only to the density; an inertial mode is restored by the Coriolis force and is therefore velocity-dominated, with its amplitude
suppressed near the axis. These two diagnostics consequently carry little of
the $i_2$ signal, and the biphase cannot be formed reliably from them.\\

The spatial structure of the combination frequencies provides a check on the
mode identifications that is independent of the phase statistics.
Bottom panels in Figure~\ref{fig:au3_biphase} shows the density perturbation at each
frequency alongside the parent modes. A quadratic coupling produces a daughter
whose angular content is fixed by the product of the parent harmonics, so
$2F$ must be purely monopolar, $F + {}^2\!f$ must be quadrupolar, and
$2\,{}^2\!f$ must contain $\ell = 0$, $2$ and $4$ together. The patterns
recovered from the simulation follow this pattern in each case; in particular
$2\,{}^2\!f$ develops the additional high-order angular structure that
distinguishes it from $F + {}^2\!f$, which no single eigenmode would exhibit.
The pattern at $i_2 + F$ reproduces that of $i_2$, as expected for coupling to
a spherically symmetric parent, at the low amplitude anticipated from the small
density perturbation of this mode.

\subsection{Gravitational Waves}    
\label{sec:gw}

\begin{figure}[t]
    \centering
    \includegraphics[width=\columnwidth]{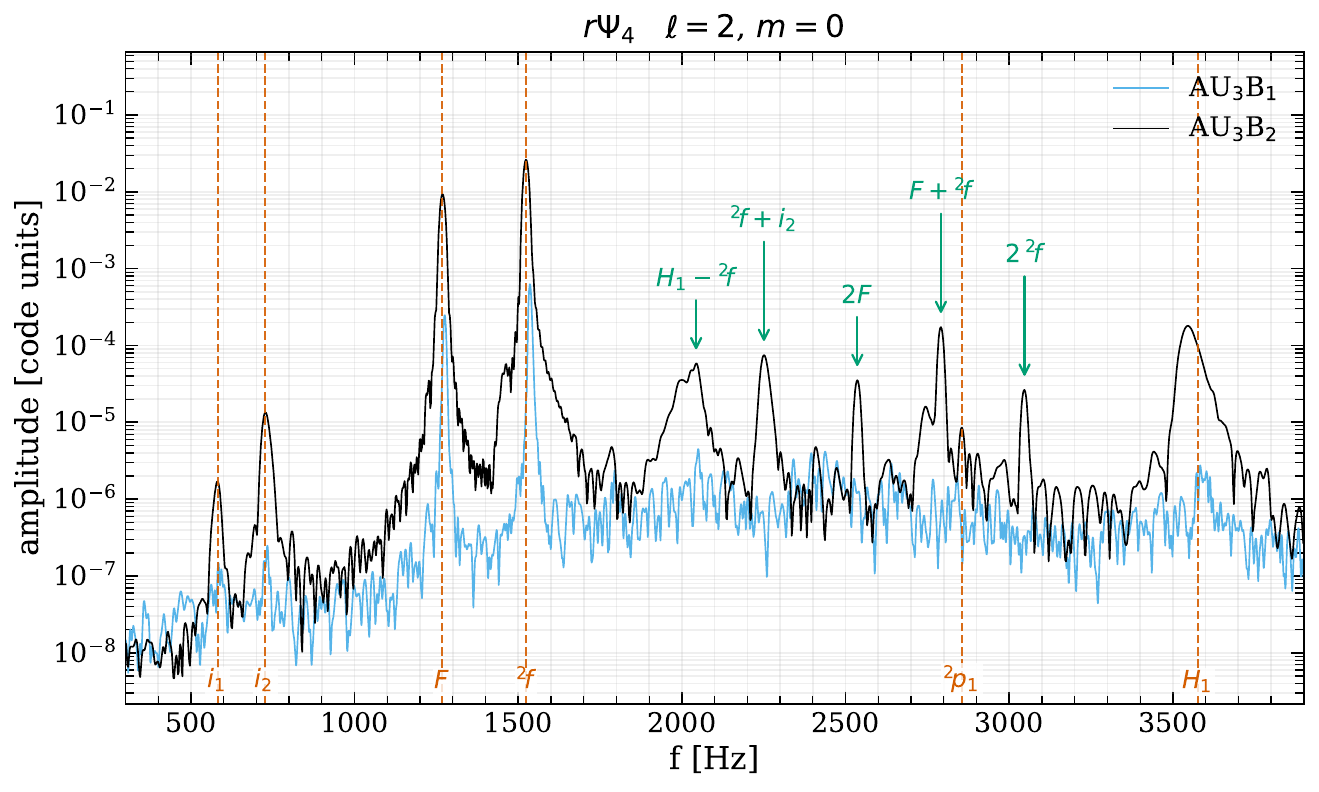}

  \caption{Spectrum of the $\ell=2$, $m=0$ component of Newman-Penrose scalar $r\Psi_4$ at $r=150M$
  for \athbo (blue) and \athbt (black).  Dashed vertical orange lines mark the
  stellar oscillation modes: the inertial modes $i_1$ and $i_2$, the quasi-radial
  fundamental $F$ and its overtone $H_1$, and the quadrupole fundamental
  $^2\!f$ and overtone $^2\!p_1$.  Arrows mark nonlinear combinations computed
  from the measured parent frequencies.}
  \label{fig:psi4_m0}
\end{figure}

To quantify the gravitational-wave emission we analyse the Newman--Penrose
scalar $\Psi_4$ \citep{Newman:1961qr}, extracted at a fixed coordinate radius
$R_{\rm GW}=150$ and decomposed into spin-weighted spherical-harmonic modes
$(\ell,m)$ \citep{Daszuta:2021ecf,Cook:2023bag}.  The axisymmetric $\ell=2$,
$m=0$ channel dominates the emission, and its spectrum is shown in
Figure~\ref{fig:psi4_m0}.

For reconstructing strain from $\Psi_4$ we discard the first $5$~ms of each record, which is dominated by the junk
radiation of the initial data. Each mode is obtained from
$\Psi_{4}^{\ell m} = \ddot{h}_{\ell m}$ by two successive integrations in
time. Double integration amplifies any constant offset or slow drift
present in $\Psi_{4}$, so after each time integration we apply a second-order
Butterworth high-pass filter with a corner frequency of $200$~Hz.

The two polarisations follow from the mode amplitudes through
\begin{equation}
  h_{+} - i h_{\times} = \sum_{\ell m} h_{\ell m}\,
  {}_{-2}Y_{\ell m}(\iota,\varphi),
  \label{eq:strain_recon}
\end{equation}
where $\iota$ is the inclination of the line of sight to the rotation axis
and $\varphi$ the azimuth.
All strain values quoted below
are evaluated at a fiducial distance of $10$~kpc.

The rotation dominated model \athbo shows peaks only at stellar oscillation modes while the magnetically dominated model \athbt\ shows combination frequencies in addition to stronger parent modes.

\begin{figure*}
  \centering
  \includegraphics[width=\textwidth]{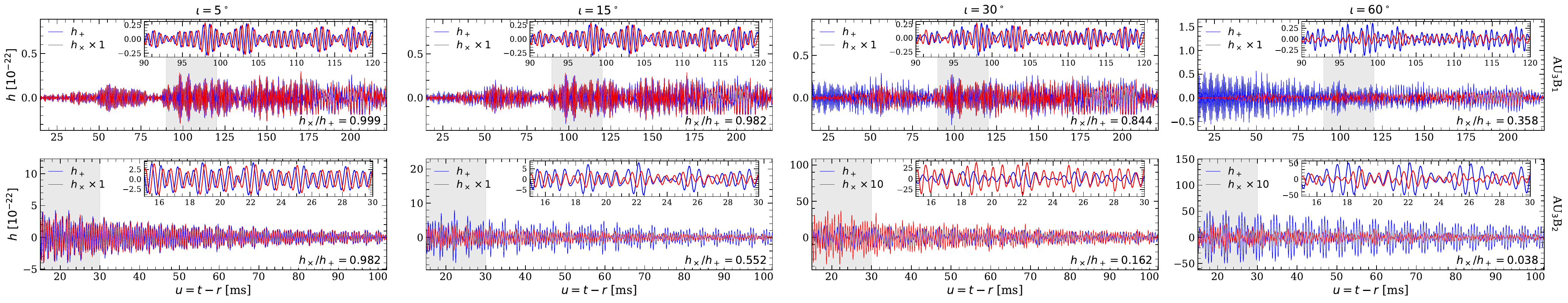}
  \caption{Gravitational-wave strain at a fiducial distance of $10$~kpc for the
  rotation-dominated model AU$_3$B$_1$ (top row) and the magnetically dominated AU$_3$B$_2$
  (bottom row), at three observer inclinations $\iota$ measured from the
  rotation axis.  Blue is $h_+$; red is $h_\times$, rescaled by the factor given
  in each legend. The shaded intervals are zoomed in the inset. The ratio of the rms amplitudes over the full record is quoted in each panel.}
  \label{fig:waveforms}
\end{figure*}

\begin{figure*}
  \centering
  \includegraphics[width=\textwidth]{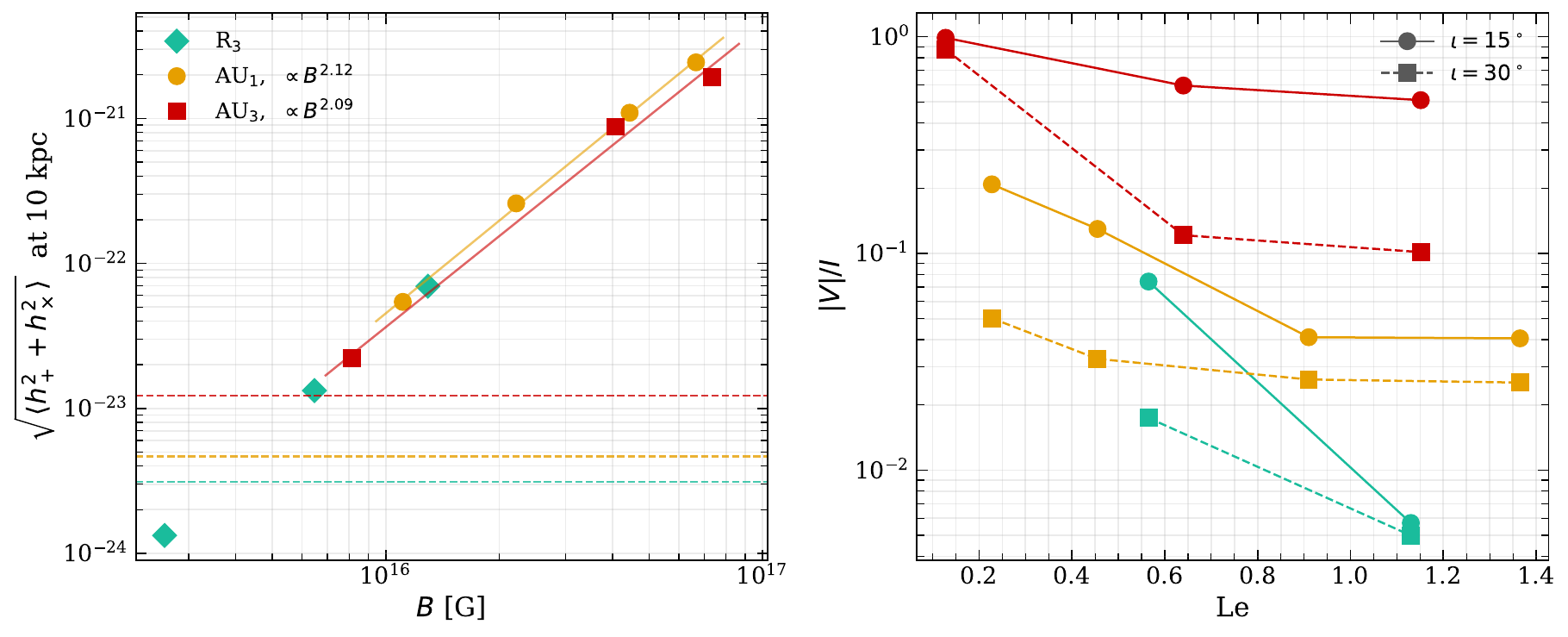}
  \caption{Gravitational-wave amplitude and polarisation for the three rotating
  families. {Left:} orientation-averaged strain amplitude,
  $\sqrt{\langle h_+^2 + h_\times^2\rangle}
   = [ (1/4\pi)\sum_{\ell m} |h_{\ell m}|^2 ]^{1/2}$, time-averaged over the
  analysis window and evaluated at $10$~kpc, against the initial average field
  strength $B$.  Dashed horizontal lines give the
  amplitude of the corresponding unmagnetised run of each family. Solid lines are power-law fits to the runs above baseline.
  {Right:} circular polarisation fraction $|V|/I$, at inclinations $\iota = 15^\circ$ (solid, circles) and
  $30^\circ$ (dashed, squares), against the initial Lehnert number
  $\Le$.}
  \label{fig:scaling}
\end{figure*}

The two regimes also have distinct imprints on both the amplitude and the
polarisation of the gravitational wave emission. Figure~\ref{fig:waveforms} shows the reconstructed strain for the
rotation-dominated model AU$_3$B$_1$ and its magnetically dominated counterpart
AU$_3$B$_2$, which share the same rotation rate and differ only in field strength,
viewed at different inclinations $\iota$ measured from the rotation axis. 
The magnetically dominated model radiates far more
strongly at every inclination, by up to two orders of magnitude in peak strain.  
The polarisation content, however, runs the other way. Near the rotation axis at $\iota = 5^\circ$ the axisymmetric
emission vanishes and only the $m \neq 0$ components survive, so both models
approach roughly similar amplitudes in the two polarisations; at $\iota = 15^\circ$ we
measure $h_\times/h_+ = 0.98$ for AU$_3$B$_1$ and $0.55$ for AU$_3$B$_2$.  
As the line of sight moves toward the equator the
ratio falls in both models.  The ratio falls far more steeply in the magnetically dominated
case, by $\iota = 60^\circ$ the rotation-dominated model retains
$h_\times/h_+ = 0.36$ while AU$_3$B$_2$ has fallen to $0.038$, an order of magnitude
lower.  The magnetically dominated model is therefore close to linearly
polarised, whereas the rotation-dominated
model retains a substantial cross component throughout.\\
We attribute this difference to the coherence of the non-axisymmetric emission.
Circular polarisation requires the non-axisymmetric mass quadrupole to hold its
shape while rotation carries it around.
The lifetime of that pattern is set by the \alfven\ time, on
which the instability reorganises the field, and the condition for coherent
emission is therefore $\tau_A > P$, which is precisely $\Le < 1$. \\
Figure~\ref{fig:scaling} shows the strain and the variation of polarisation across $\Le$ for different models .  
The left panel shows the orientation-averaged strain amplitude against the initial average field
strength for three rotating families.  Within each family the amplitude follows
a power law close to $h \propto B^{2}$, with measured indices of $2.12$ for
AU$_1$ and $2.08$ for AU$_3$. The dashed lines give the amplitude of the corresponding
unmagnetised run of each family; the R$_3$ model with weakest field lies below its own
unmagnetised baseline and carries no measurable magnetic signal, so R$_3$ retains only two
usable points and is not fitted.\\
The right panel shows the circular polarisation fraction $|V|/I$ against the
Lehnert number, where $V = 2\langle \mathcal{H}[h_+]\,h_\times\rangle$ and $I = \mathrm{Var}(h_+) + \mathrm{Var}(h_\times)$, where $\mathcal{H}$ denotes the Hilbert transform, we compute $\mathcal{H}$ with FFTs, by applying a $90^\circ$ phase shift to each positive-frequency component of $h_+$. 
$\mathrm{Var}(h) = \langle h^2\rangle - \langle h\rangle^2$ is the variance
over the same interval. $I$ and $V$ are the gravitational-wave analogues of the
Stokes parameters for total and circularly polarised power.
Unlike $h_\times/h_+$, the quantity $|V|/I$ is invariant under the detector polarisation angle, and it runs from $0$ for a purely axisymmetric ($m = 0$) deformation to $\approx 1$ for a rigidly rotating triaxial star viewed away from the equatorial plane. Within every family and at both inclinations the fraction
falls monotonically with increasing $\Le$ and then flattens as
$\Le \rightarrow 1$, so the loss of circular polarisation saturates at the
regime boundary itself.


\begin{figure}
  \centering
  \includegraphics[width=\columnwidth]{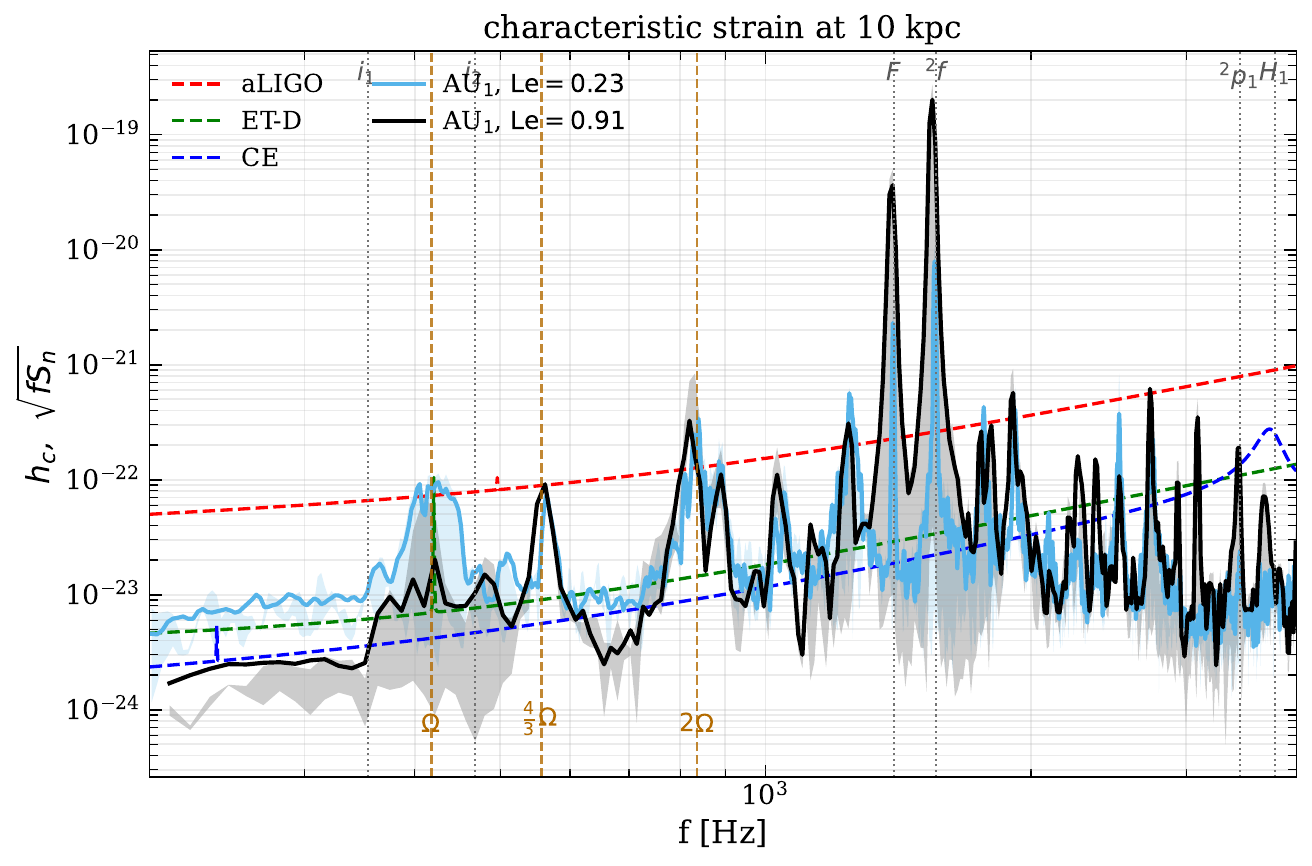}
  \caption{Characteristic strain $h_c$ at $d=10$~kpc,
  compared with $\sqrt{f S_n}$ for aLIGO, ET-D and Cosmic Explorer (dashed).
  Solid curves are averaged over source orientation using the orthonormality
  of the spin-weighted harmonics; the shaded band spans the extreme viewing
  angles, $\iota=0^\circ$ and $90^\circ$.}
  \label{fig:hchar}
\end{figure}

\begin{figure}
  \centering
  \includegraphics[width=\columnwidth]{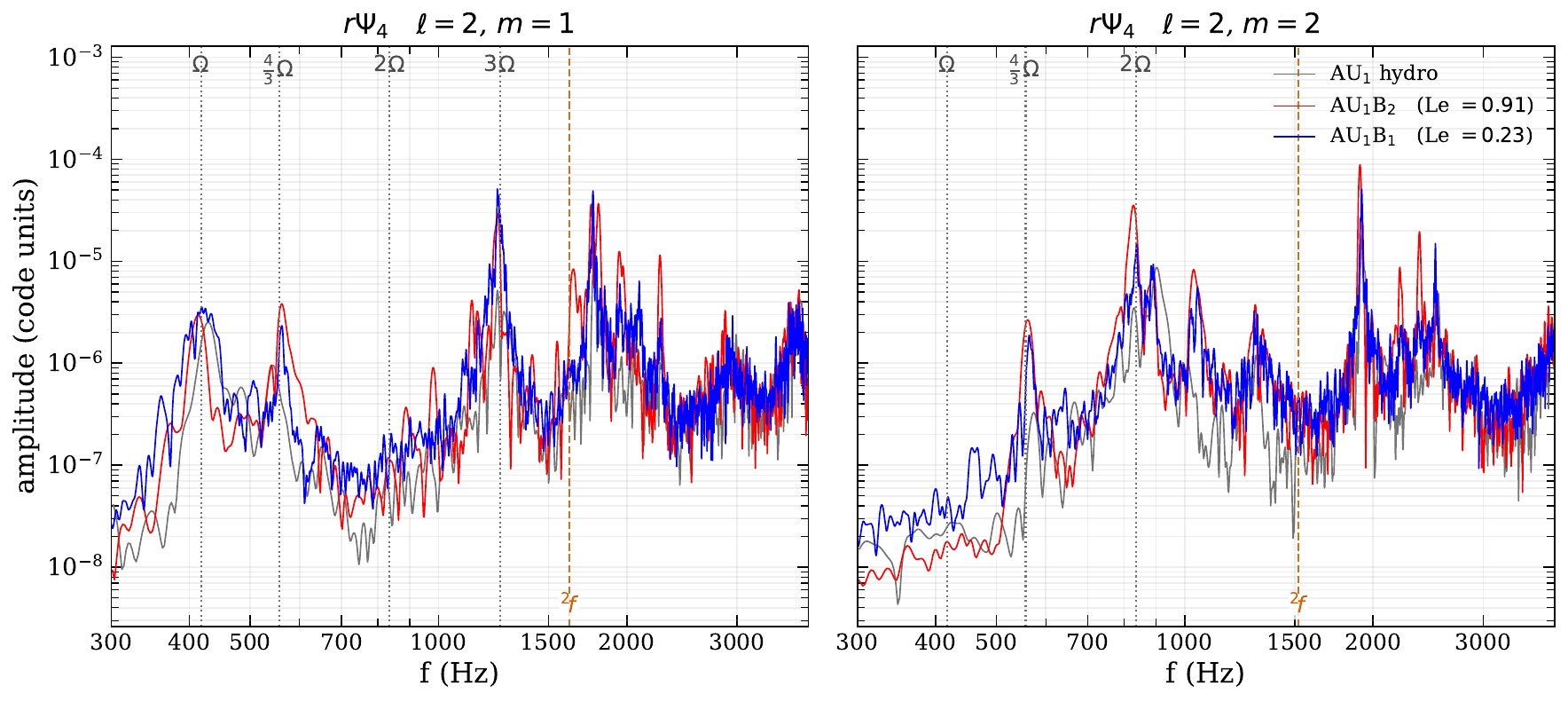} \\[2.0mm]  
  \includegraphics[width=\columnwidth]{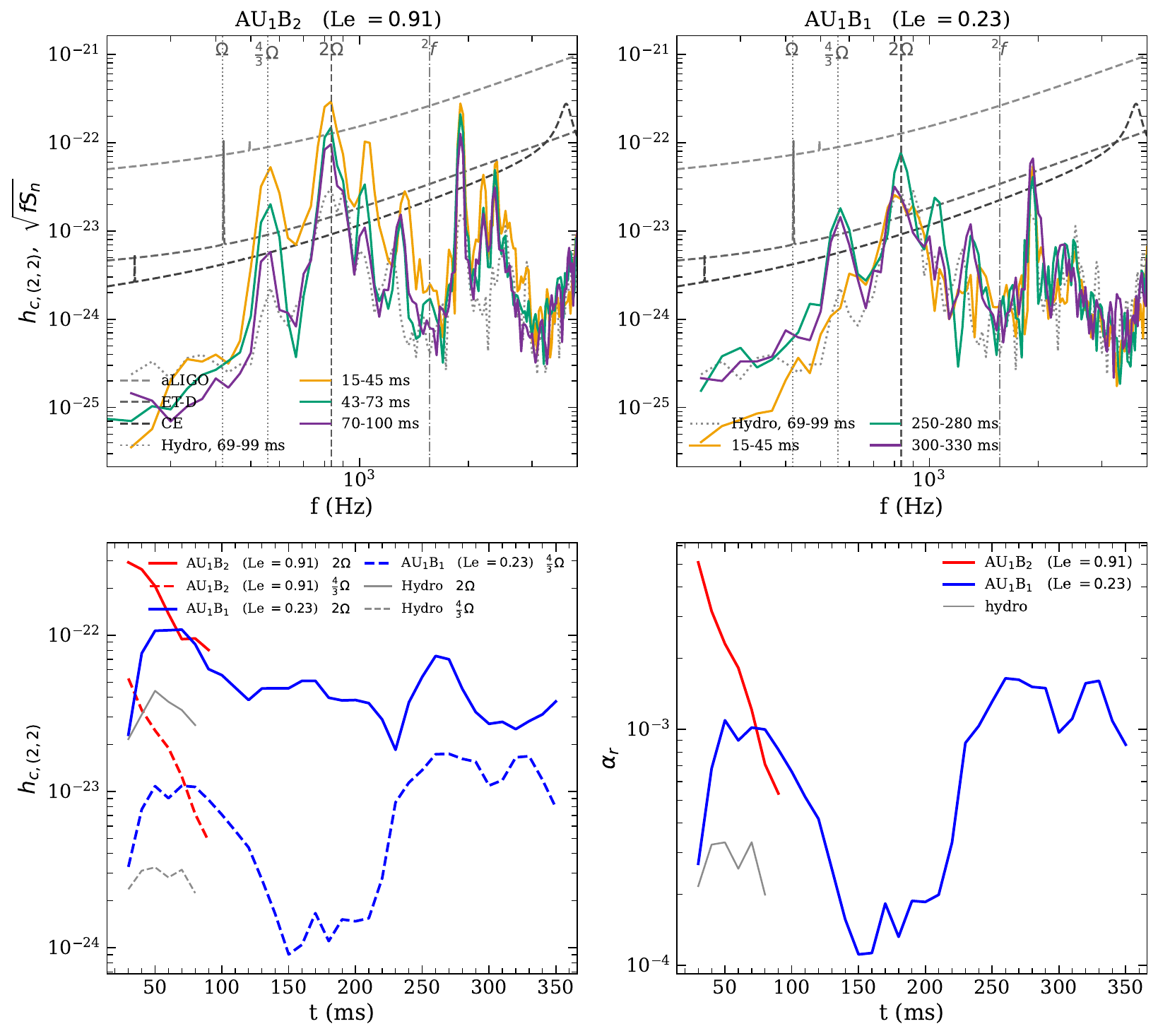}
  \caption{Mode content and persistence of the non-axisymmetric
  emission in AU$_1$. {Top row:} amplitude of $r\Psi_{4}$ for the
  $\ell = 2$, $m = 1$ and $m = 2$ modes against frequency, for
  the unmagnetised run (grey), the magnetically dominated \aobt\ (red) and
  the rotationally dominated \aobo\ (blue).
  {Middle row:} Characteristic strain of the $(\ell,m)=(2,2)$ mode in successive $30$~ms
windows for \aobt (left) and \aobo (right), with the unmagnetised run shown dotted and the
aLIGO, ET-D and Cosmic Explorer sensitivity curves for reference.
Bottom left: Peak $h_{c,(2,2)}$ in the $2\Omega$ (solid) and
$\tfrac{4}{3}\Omega$ (dashed) bands against window centre. 
Bottom right: The $r$-mode amplitude
$\alpha_{r}$ inferred from the $\tfrac{4}{3}\Omega$ band.}
  \label{fig:persist}
\end{figure}

Figure~\ref{fig:hchar} compares the gravitational-wave emission with the
sensitivity of current and planned detectors. We show the characteristic
strain $h_c = 2f|\tilde h(f)|$ for a source at a distance of $d = 10$~kpc,
where $\tilde h(f)$ is the Fourier transform of the strain $h(t)$. The highest power lies in the two acoustic modes $F$ and $^2\!f$. The peak strain at the $^2\!f$ frequency reaches $7.6\times10^{-21}$ for \aobo and
$1.8\times10^{-19}$ for \aobt.
The rotational lines at $\Omega$, $\tfrac{4}{3}\Omega$ and
$2\Omega$ are weaker by three orders of magnitude but still rise above the
third-generation curves, so they are not inaccessible in principle. These
fields, $1.1\times10^{16}$ and $4.4\times10^{16}$~G, are larger than
the surface dipoles inferred for Galactic magnetars. Scaling the emission as
$h \propto B^{2.0}$, a star with an average interior field of $10^{15}$~G at
$10$~kpc would give $h_c = 6.2\times10^{-23}$ at the $^2\!f$ line and
signal-to-noise ratios of $0.02$, $0.14$ and $0.22$ for aLIGO, ET-D and
Cosmic Explorer respectively, i.e.\ no detection. Requiring
${\rm SNR} = 8$ for a Galactic event places the threshold at
$6.1\times10^{15}$~G for Cosmic Explorer, $7.5\times10^{15}$~G for ET-D and
$2.1\times10^{16}$~G for aLIGO. Detection of this emission from a Galactic
magnetar would therefore require the interior field to exceed the inferred
surface dipole by a factor of a few, as expected if a strong toroidal
component is confined to the interior; conversely, a non-detection during a
Galactic event constrains the interior field to lie below these values.
In the lower-frequency band two further peaks appear, at $2\Omega$ and close
to $\tfrac{4}{3}\Omega$. The first is the signature of a non-axisymmetric
mass quadrupole carried around by rotation, and the second lies at the
frequency expected for the $\ell = m = 2$ $r$-mode. 
We note that the simulations differ
in length, $360$~ms for \aobo against $112$~ms for \aobt, and $h_c$
accumulates with the number of cycles, so this comparison is made at unequal
integration times. Neither feature is long-lived on secular timescales, both
are excited by the magnetic instability and weaken as the magnetic energy
is depleted, with numerical dissipation contributing at late times.\\
\\
In order to follow the persistence of the non-axisymmetric emission we decompose the
strain by azimuthal modes and track it in successive windows.
The top row of Figure~\ref{fig:persist} shows the spectra of the
$(2,1)$ and $(2,2)$ modes of $\Psi_{4}$. 
The $2\Omega$ line appears in the $(2,2)$ mode, as expected for a
quadrupolar deformation carried around by the rotation. As expected
the $(2,1)$ mode contains a peak at $\Omega$, but the
strongest peak lies near $3\Omega$. It is also present in the unmagnetised run and
is enhanced by the field. Its frequency matches a coupling between two
rotational lines $\Omega+2\Omega$, but the
$(2,1)$ mode itself shows no peak at $2\Omega$, and we have not established
phase locking between the components, so we do not identify it as a mode
coupling.\\ 

The middle panels show the characteristic strain computed from the $(\ell,m) = (2,2)$ component of the
strain in successive $30$~ms windows. The
magnetically dominated model begins with the larger amplitude at 
frequencies $2\Omega$ and $\tfrac{4}{3}\Omega$, but the field decays quickly and the deformation is not
sustained, so the peaks fall steadily throughout the record. The
rotationally dominated model is weaker at the outset and persists. The
$2\Omega$ line is still present at later epochs. 
This difference in persistence of non-axisymmetric mode is consistent with the decline of
the circular polarisation fraction with increasing $\Le$ reported in
Section~\ref{sec:gw}, since circular polarisation requires the
non-axisymmetric pattern to survive over few rotation period. The lower-left
panel shows the peak $h_c$ in each window. The value of $h_c$ from 
unmagnetised runs are shown by gray lines.
\\
The lower-right panel converts the $\tfrac{4}{3}\Omega$ amplitude into an
$r$-mode amplitude  
 $\alpha_r=0.028\left(\frac{h_0}{10^{-24}}\right)\left(\frac{r}{1 kpc}\right)\left(\frac{100Hz}{f}\right)^3$ following \citet{Owen:2010ng}.
The resulting $\alpha_r$ lies
between $10^{-4}$ and $5\times10^{-3}$, reaching values comparable to the
lowest parametric instability thresholds obtained in nonlinear saturation
studies \citep{Arras:2002, Bondarescu:2009}. One restriction is worth stating here. The mode is driven by the magnetic
instability on a dynamical timescale, and not grown by the
gravitational-radiation instability over the secular timescales assumed in
those studies. We therefore
report $\alpha_r$ as the amplitude to which magnetic reorganisation drives
the mode, and not as evidence that the mode is nonlinearly saturated or unstable state.

\begin{figure}
  \centering
  \includegraphics[width=\columnwidth]{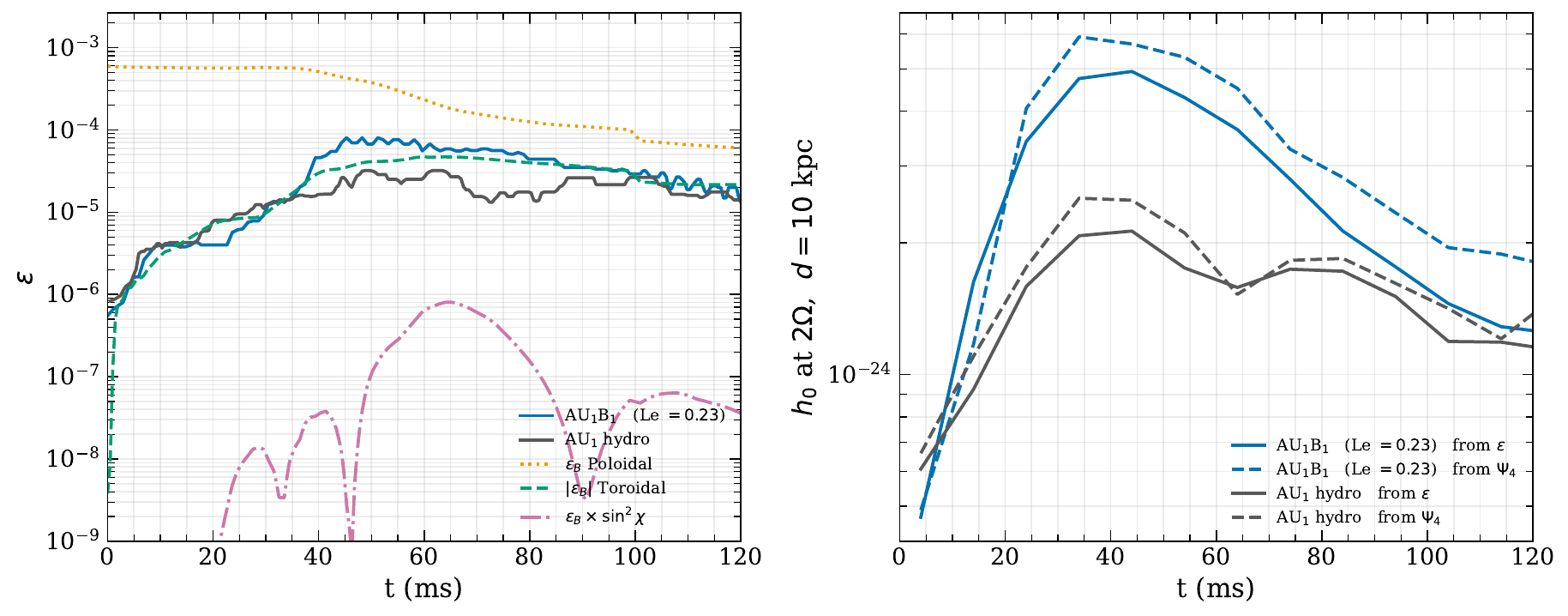}
  \caption{Ellipticity and gravitational-wave strain of model \aobo
($\mathrm{Le}=0.23$). Ellipticity
$\varepsilon$ computed from the
simulation density field, compared with
the analytic magnetic deformations of \citet{Haskell:2007bh} for an $n=1$
polytrope. \textit{Right.} 
Amplitude $h_{0}$ of the $2\Omega$ line at $d=10\,\mathrm{kpc}$,
computed from the measured ellipticity and from the $(l,m)=(2,2)$ component of $\Psi_{4}$. }
  \label{fig:ellipticity_strain}
\end{figure}

\begin{figure}
  \centering
  \includegraphics[width=\columnwidth]{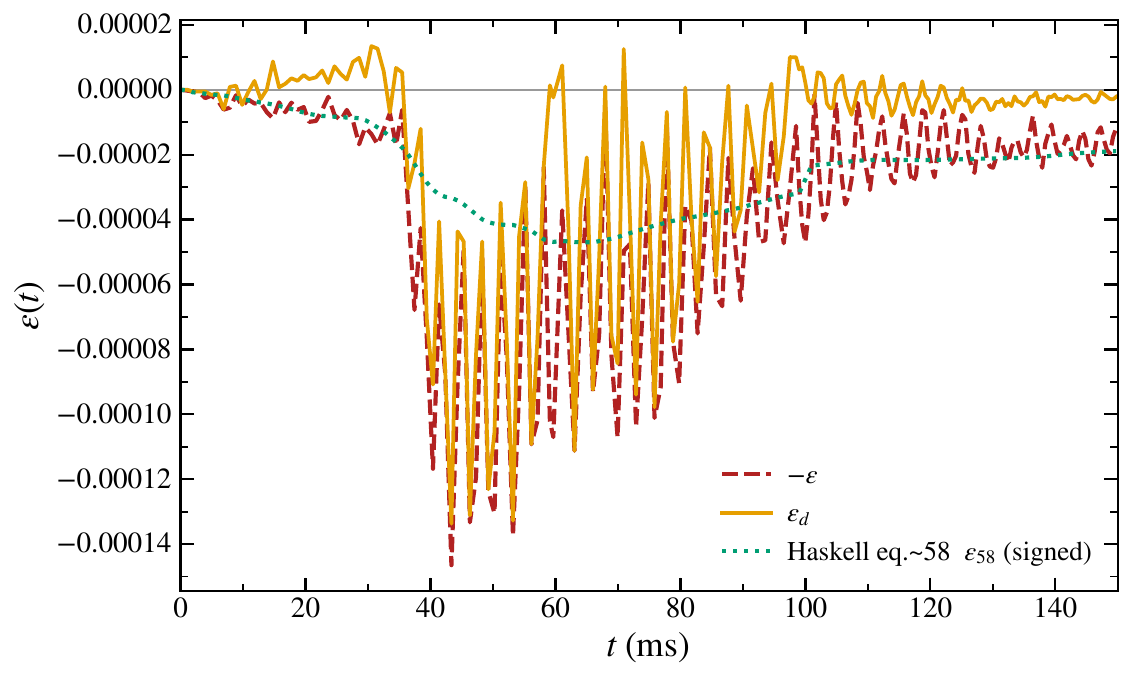}
  \caption{Ellipticity for model \aobo\ demodulated at $2\Omega$ and against the signed toroidal
deformation of \citet{Haskell:2007bh} Eq.~(58) (green dotted)}
  \label{fig:ellipticity_demod}
\end{figure}

We quantify the non-axisymmetric mass deformation of model \aobo through the
ellipticity
\begin{equation}
  \varepsilon \;=\;
  \frac{\sqrt{\left(I_{xx}-I_{yy}\right)^{2}+4I_{xy}^{2}}}{I_{zz}} ,
  \label{eq:eps_def}
\end{equation}
evaluated from the simulation density field with $z$ the rotation axis and
$I_{jk}=\int \rho\,(r^{2}\delta_{jk}-x_{j}x_{k})\,\sqrt{\gamma}\,d^{3}x$.
The combination in Eq.~\eqref{eq:eps_def} is the
  difference of the two equatorial principal moments written without
  reference to the principal-axis frame, so it is invariant under
  rotation about $z$ and equal to the $(I_{xx}-I_{yy})/I_{zz}$ when
  computed in the rotating frame for a rigidly rotating star, and is
  therefore equivalent to the definition used in continuous gravitational-wave searches \citep{Jaranowski:1998,Johnson:2013}.\\
The left panel of Fig.~\ref{fig:ellipticity_strain} shows the evolution of
$\varepsilon$ together with that of an identical unmagnetised model at the same
resolution. Both start at $\varepsilon \simeq 5\times10^{-7}$, set by the
Cartesian discretisation of the axisymmetric initial data, and both grow by two
orders of magnitude over the first 40~ms. The magnetised model peaks at
$\varepsilon \simeq 8\times10^{-5}$ at $t \simeq 45$~ms and the unmagnetised one
at $\simeq 3\times10^{-5}$, and after $t \simeq 85$~ms, both settle near $2\times10^{-5}$. The deformation measured in Eq.~\eqref{eq:eps_def} is therefore a non-axisymmetric deformation seeded by the Cartesian discretisation of the
axisymmetric initial data, which the field modifies during the reorganisation.

The right panel tests the gravitational-wave extraction. We compute the strain
amplitude of the $2\Omega$ line in two independent ways. The solid lines use the
quadrupole relation $h_{0}=4\pi^{2}G I_{zz}\varepsilon f^{2}/(c^{4}d)$ with
$f = 2/P = 837\,\mathrm{Hz}$, 
\citep{Lasky:2011un, Haskell:2023yrv} and $d = 10\,\mathrm{kpc}$. The dashed
lines use the $(2,2)$ mode of the Newman--Penrose scalar $\Psi_{4}$ integrated
twice in time. The two determinations agree in shape and timing for both the
magnetised and the unmagnetised run, peaking together at $t \simeq 35$--$45$~ms
and declining together thereafter. \\
On theoretical grounds we expect that the initial
  poloidal field configuration will imprint an oblate deformation on
  the star, which will be axially symmetric around the magnetic
  axis. If the magnetic axis is inclined with respect to the rotation
axis by an angle $\chi$ we may use the corrected version of the
analytic results of \citet{Haskell:2007bh, Haskell:2008erratum} and
estimate $\varepsilon_{\rm pol} \simeq +2.3\times10^{-12}\,(R/10\,\mathrm{km})^{4}
(M/1.4\,M_{\odot})^{-2}(\bar{B}/10^{12}\,\mathrm{G})^{2}\sin^2\chi$. This
estimate is plotted in figure ~\ref{fig:ellipticity_strain}, where we
see that the predicted ellipticity would be significantly smaller,
approximately two orders of magnitude, than
what we measure in our simulations. Our models, on the other hand,
develop a strong toroidal field, that is expected to deform the star
as \citet{Haskell:2007bh, Haskell:2008erratum}:
\begin{equation}
\varepsilon_{\rm tor} \simeq -1.5\times10^{-12}\,(R/10\,\mathrm{km})^{4}
(M/1.4\,M_{\odot})^{-2}(\bar{B}/10^{12}\,\mathrm{G})^{2},
\label{toroidal_def}
\end{equation}
where $\bar{B}^{2}=V^{-1}\!\int B^{2}\,dV$ is taken separately for the
poloidal and toroidal components of the field. Note that if the
toroidal field is symmetric around the dipolar magnetic axis, we may
expect a similar reduction factor of $\approx \sin^2\chi$ also in
this case. However, as the field is formed dynamically during the
evolution, and is strongly multipolar, we may expect non linear
couplings between different $(l,m)$ components to lead to the
deformation in Eq.~\ref{toroidal_def}. In fact, comparing the prediction
in Eq.~\ref{toroidal_def} to our extracted ellipticity in
Fig.~\ref{fig:ellipticity_strain}, we find good agreement with our
results. To further confirm this hypothesis we set out to understand
the sign of the ellipticity. In Figure \ref{fig:ellipticity_demod}, we plot $\varepsilon_d = (
        (I_{xx} - I_{yy})\cos(2\Omega t)
        + 2I_{xy}\sin(2\Omega t)
    ) / I_{zz}$, along with the ellipticity expected from a pure toroidal
    field (green color). We see that the ellipticity measured in
    magnetised run is noisy, as our star is not exactly rigidly
    rotating. The value is larger than the expected $m=0$ ellipticity, but
    nevertheless is clearly negative, as expected for a toroidal
    field. At later times the ellipticity remains fairly stable and
    consistent with the expectations for a prolate star deformed by a
    toroidal field, although we cannot confidently claim agreement, as
  at this stage the deformation is comparable to the numerical noise
  floor estimated from the pure hydro simulations.

\section{Discussion and Conclusions}
\label{sec:conclusions}

We have presented a systematic study of magnetic field evolution in
rotating neutron stars using three-dimensional GRMHD simulations with
the code \AK, spanning a range of rotation rates and field strengths in
both full GR and the Cowling approximation. Our central result is that
the long-term evolution of an initially poloidal field is governed by
the competition between the \alfven crossing timescale and the rotation
period, quantified by the Lehnert number $\Le = P/\tau_A$, which
separates the evolution into two distinct regimes.

For $\Le > 1$ (magnetically dominated), the Tayler instability develops before rotation can act, driving rapid
poloidal decay toward a weak-toroidal, low-energy state, consistent
with non-rotating and slowly rotating
studies~\cite{Sur:2020hwn, Sur:2021awe, Cook:2025zzy}. For $\Le < 1$
(rotationally dominated), the Coriolis force suppresses the instability,
lengthening its timescale to $\tau_{\rm rot} \sim \tau_A^2/P =
\tau_A/\Le$. This opens a window during which differential rotation,
developing from the initially rigid state through non-uniform magnetic
torques, winds the poloidal field into a strong toroidal component via
an $\Omega$-dynamo. Crucially, $\Le < 1$ acts twice in favour of
amplification, increasing the forcing while lengthening the damping
timescale, so that the toroidal field grows persistently.

Magnetic helicity governs the long-term stability of these configurations.
The total helicity starts at zero and remains small throughout, but the two
hemispheres develop helicity of opposite sign through differential winding,
and the kink instability breaks this symmetry to leave a small net
helicity. Because the helicity decays more slowly than the magnetic energy,
the field then relaxes toward a minimum-energy state at approximately fixed
helicity~\cite{Taylor:1974PhRvL..33.1139T, Taylor:1986RvMP...58..741T},
giving a stable, long-lived twisted torus. The magnetically dominated models
establish no sustained helicity and relax to a weakly structured state.

The spectral and modal diagnostics reinforce this picture. In every model
the spectrum begins dominated by large-scale power and develops a flatter
region between $k \simeq 0.2$\,km$^{-1}$ and $k \simeq 1$\,km$^{-1}$ as the field is
reorganised, but the two regimes differ in where the energy goes. At low
$\Le$ power grows at all scales, including the largest, with the spectral
peak shifting steadily to higher $k$ as winding builds toroidal structure;
at high $\Le$ the peak collapses by about an order of magnitude over the
evolution. The azimuthal mode decomposition shows the same division, the
$m = 0$ reservoir built by coherent winding survives and dominates
throughout at low $\Le$, whereas above the threshold it is depleted by 
the non-axisymmetric modes.
This has a direct implication for secular magnetothermal models, which
typically assume a smooth initial field. Our results suggest the interior
field emerging from the dynamical phase is instead turbulent and mixed.

The instability also excites a spectrum of stellar oscillation modes, most
strongly in the magnetically dominated regime. From the power spectrum of
the central rest-mass density and the decomposition of the Newman--Penrose
scalar $\Psi_4$ we identify the fundamental quasi-radial and quadrupole
modes, their overtones, and inertial modes. 
The magnetically dominated models additionally show peaks at combination
frequencies. A biphase analysis identifies these as genuine quadratic
daughters of $F$ and $^2\!f$. 
The instability therefore drives the oscillations
into the nonlinear regime.

The two regimes are distinguishable in the gravitational-wave emission by
amplitude and by polarisation. The magnetically dominated models radiate
far more strongly at every inclination, and within each rotation family the
orientation-averaged strain follows $h \propto B^{2}$.
The polarisation runs the other way, the circular
polarisation fraction $|V|/I$ falls monotonically with increasing $\Le$ and
flattens as $\Le \rightarrow 1$, so the magnetically dominated models are
close to linearly polarised while the rotation-dominated models retain a
substantial cross component.

The rotationally dominated models show evidence also for continuous
gravitational wave emission, both by transient $r$-modes, which we
believe are excited during the initial  magnetic field rearrangement,
and by longer lived `mountains' emitting at twice the rotation
frequency, with an amplitude that is consistent with that expected for
a prolate, toroidally dominated magnetic star.

The comparison with the Cowling approximation shows that the dynamical
spacetime affects the evolution quantitatively. 
Both treatments reproduce the same regime separation,
but the Cowling approximation systematically overestimates the toroidal
amplification. Allowing the metric to respond to the redistributed magnetic
stresses opens an additional channel through which energy leaves the
magnetic field, which the fixed-metric evolution lacks and instead
redirects into winding. 

Several simplifications should be kept in mind. We adopt a 
polytropic equation of state and neglect stratification; since
stratification adds a restoring force, its inclusion would further
suppress the instability and extend the field's lifetime, strengthening
our conclusion. We also omit the crust, superconductivity, and realistic
microphysics.

The initial field in our models is confined to the stellar interior, with
no external dipole component. A field threading the surface alters the
boundary condition on the interior evolution and supplies an exterior
reservoir of magnetic energy and helicity that our models do not carry.
Configurations of this kind, with an external dipole field together with an
interior toroidal component, have been evolved by
\citet{Capobianco:2026}, while the more complicated initial geometries
presented recently by \citet{Li:2026} remain to be explored in this
context. 

The criterion itself, however, appears robust to these details.
\citet{2026arXiv261028609R} have evolved strongly magnetised
supramassive neutron stars close to the mass-shedding limit, using a
microphysical equation of state, poloidal fields up to $\sim 10^{17}$~G,
and configurations in which the poloidal field threads the surface and 
extends into the exterior as a
dipole. They find the same division for $\Le \lesssim 1$, the Tayler
instability is too slow to disrupt the toroidal field as winding generates
it and a strong toroidal component develops, whereas for $\Le \gtrsim 1$
the instability destroys the toroidal field as fast as it is produced and
its growth stalls. 

That this separation is recovered with an exterior
field, at a different mass and equation of state, and at field strengths an
order of magnitude above ours, supports $\Le$ as the controlling parameter
and not a feature of our particular sequence. 

Finally, our
simulations cover the dynamical phase rather than the secular evolution,
so the computed topology is best understood as the birth condition from
which the slow evolution proceeds.

In summary, rotation is decisive in shaping the internal magnetic
architecture of neutron stars, with the interior topology set by the
competition between magnetic and rotational timescales encapsulated in
$\Le$. For $\Le > 1$ the Tayler instability yields a poloidal, weakly
toroidal state; for $\Le < 1$ differential winding builds a strong
toroidal field stabilised by a topologically protected helicity. This
separation is imprinted on the turbulent spectrum, the mode structure,
and the gravitational-wave emission, and full general relativity is
essential to its accurate modelling. Extending this framework to
differentially rotating and stratified configurations, and connecting
the field topologies to prediction of both burst like and long lived gravitational-wave signals, are the natural next steps.

\begin{acknowledgments}
  We thank Aurora Capobianco for discussions, and RJ thanks Samuel Lander for
  helpful discussions on magnetic instabilities.

  RJ, SB, BH acknowledge support for the MERLIN project. MERLIN is
  funded by the Deutsche Forschungsgemeinschaft (DFG) and the Narodowe
  Centrum Nauki (NCN) OPUS-LAP grant number 2022/47/I/ST9/01494, under
  the EU weave initiative.
     WC is supported by a Royal Society University Research Fellowship (URF\textbackslash R1\textbackslash 261458).
    SB acknowledges support by the DFG project ``Magnetfelddynamik in
  Neutronensternen Sternen'' MERLIN (MERLIN; BE 6301/6-1
  Projektnummer: 524726453).
    SB acknowledges support by the EU Horizon under ERC Consolidator
  Grant, no. InspiReM-101043372.
  
  We acknowledge the EuroHPC Joint Undertaking for awarding this
  project access to the EuroHPC supercomputers, LEONARDO, hosted by
  CINECA (Italy) and the LEONARDO consortium; LUMI, hosted by CSC
  (Finland) and the LUMI consortium; and KAROLINA hosted by
  IT4Innovations National Supercomputing Center (Czech Republic)
  through an EuroHPC Benchmark Access call (EHPC-BEN-2024B10-018). 
      We acknowledge ISCRA for awarding this project access to the LEONARDO supercomputer, owned by the EuroHPC Joint Undertaking, hosted by CINECA (Italy) through projects IsCc8\_MERLIN0 and IsB31\_MERLIN1.
  The authors gratefully acknowledge the Gauss Centre for Supercomputing e.V. (www.gauss-centre.eu) for funding this project by providing computing time on the GCS Supercomputer JUWELS \citep{JUWELS:2021a} at Jülich Supercomputing Centre (JSC) through project MAGWAVE.
  The authors gratefully acknowledge the Gauss Centre for Supercomputing e.V. (www.gauss-centre.eu) for funding this project by providing computing time on the GCS Supercomputer SuperMUC-NG Phase 2 at Leibniz Supercomputing Centre (www.lrz.de) through projects pn67xo and pn46wo.
    
  Computations were also performed on the ARA and Draco clusters at
  Friedrich Schiller University Jena and on the {\tt Tullio} INFN
  cluster at INFN Turin. The ARA cluster is funded in part by DFG
  grants INST 275/334-1 FUGG and INST 275/363-1 FUGG, and ERC Starting
  Grant, grant agreement no. BinGraSp-714626. 
  Analysis and test runs
  were performed on the CHUCK cluster at the Nicolaus Copernicus
  Astronomical Center, Polish Academy of Sciences (CAMK PAN), Warsaw.

\end{acknowledgments}

\appendix

\section{Non rotating model}
\label{sec:tovstar}

\begin{figure}[ht]
    \centering
    \includegraphics[width=\columnwidth]{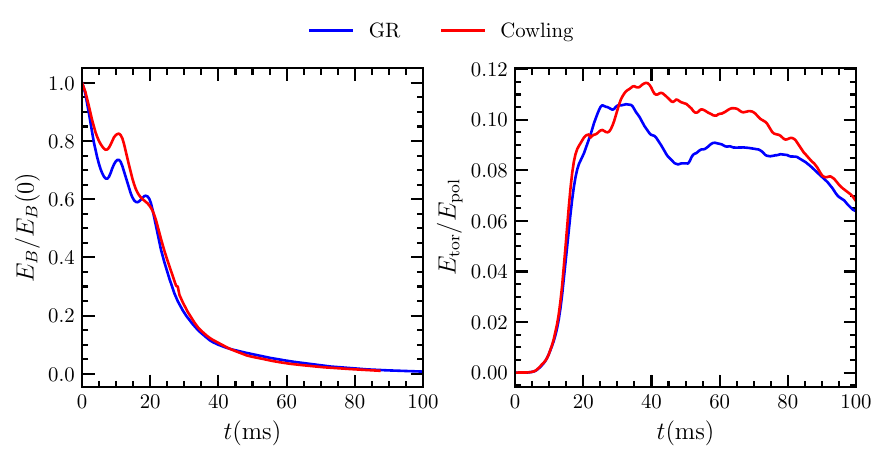}
    \caption{GR (blue) and Cowling (red) evolution of model AU$_0$.}
    \label{fig:tovcomp}
\end{figure}

Figure~\ref{fig:tovcomp} compares the GR and Cowling evolutions of
non-rotating model AU$_0$. The total magnetic energy is reproduced almost
exactly by the two treatments. Both show the same oscillatory decline over
the first ${\sim}20$~ms, differing only in the depth of the early minima,
followed by the same rapid decay. and both retain under $2\%$ of
their initial magnetic energy by $100$~ms.

The ratio of the field components (right panel) agrees closely as
well. Both runs build the toroidal field over the same interval, peak near
$E_{\rm tor}/E_{\rm pol} \simeq 0.11$ at $t \simeq 25$--$35$~ms, and decline
to ${\sim}0.065$ by the end of the evolution. The Cowling approximation therefore
reproduces both the magnetic energy budget and the field partition to
within a few per cent for the non rotating model. 
The differences reported in Section~\ref{sec:cowling} are therefore
specific to the rotating models, where winding regenerates
it continuously. 

\section{Growth of Toroidal field}
\label{sec:bphigrowth}
\begin{figure*}[ht]
    \centering
    \includegraphics[width=0.95\textwidth]{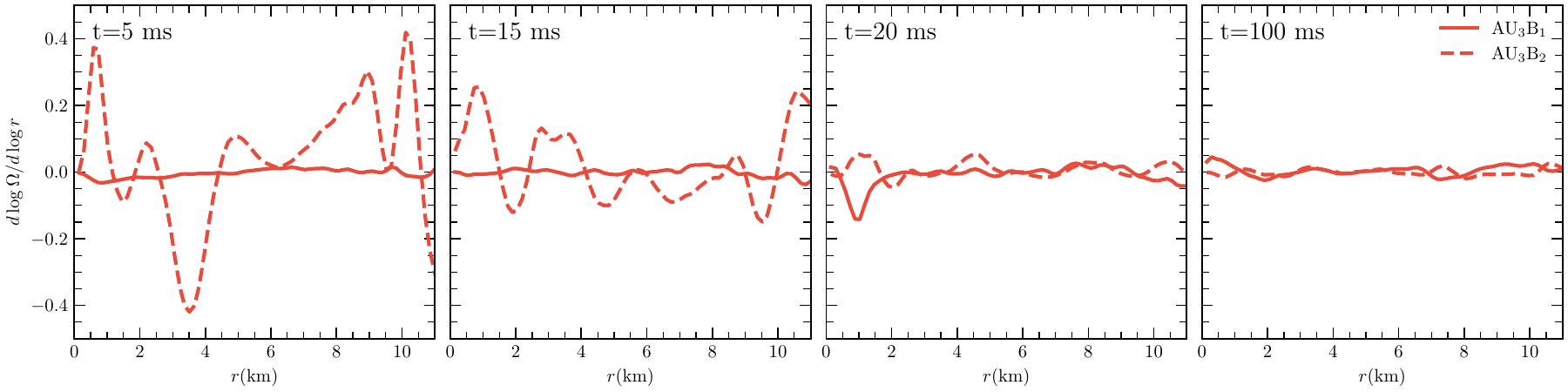}
    \includegraphics[width=0.95\textwidth]{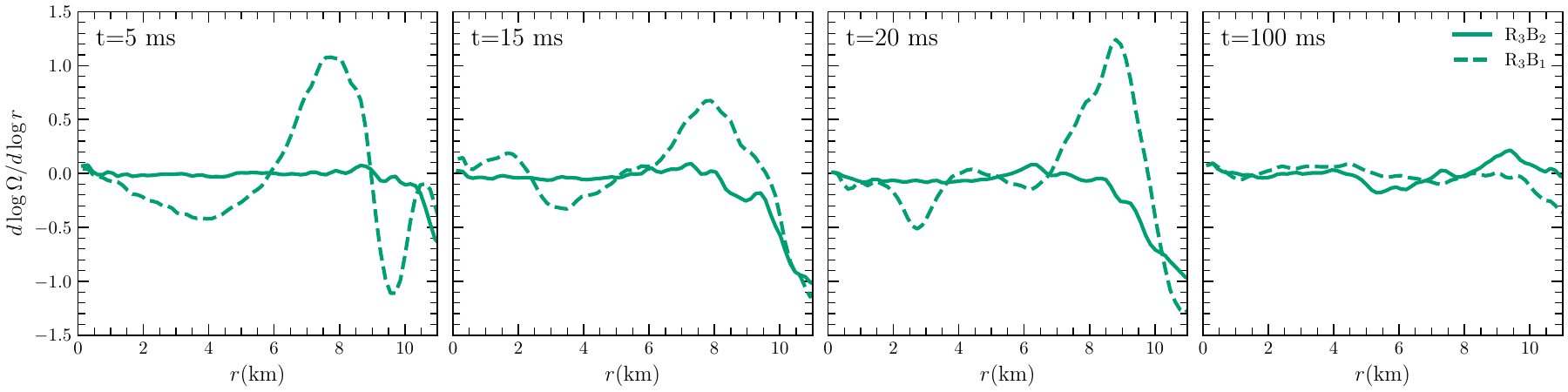}
    \caption{Evolution of the azimuthally averaged shear parameter
      in the equatorial plane for $\rm AU_3$ (top-row) and $\rm R_3$ models.}
    \label{fig:qpar}
\end{figure*}

The amplification of the toroidal field in our simulations is driven
by the emergence of differential rotation at early times in our
initially rigidly rotating systems, qualitatively consistent with
\citet{Pinas:2025, 2026arXiv261028609R}. This is illustrated in Figure~\ref{fig:qpar},
which shows the evolution of the shear parameter $q \equiv d\log\Omega
/ d\log r$ for the representative slow and fast rotating models $\rm R_3$
and $\rm AU_3$. Differential rotation arises because the magnetic braking
timescale on which the field attempts to enforce rigid rotation
is comparable to or longer than the Alfv\'en timescale, allowing
the magnetic torques to redistribute angular momentum unevenly across
the star. Models with a stronger initial field, such as \sthbo and
\athbo, develop differential rotation more rapidly, as the shorter
Alfv\'en timescale accelerates the magnetic torque response. However,
this shear is transient, once the field has reorganised and the
magnetic torques have redistributed angular momentum, the differential
rotation subsides.

Given the presence of a strong initial poloidal field $B_p$, differential rotation drives an $\Omega$-dynamo, and the toroidal field $B_\phi$ evolves according to \cite{Barrere:2022A&A...668A..79B, Eksi:2026arXiv260321103E}:
\begin{equation}
    \frac{dB_\phi}{dt}=q\Omega B_p-\frac{B_\phi}{\tau_{\rm{rot}}},
    \label{eq:omegaeff}
\end{equation}

where $\Omega$ is the stellar angular velocity and $\tau_{\rm{rot}}=\tau_{\rm A}^2/P=P/\Le^2$ is the rotation-modified instability timescale (which differs from the initial period $P$).
$\Le<1$, i.e. the rapid rotation regime, therefore implies not only larger $\Omega$, thus strengthening the forcing term, but also a longer damping timescale \citep[see][for details]{2026arXiv260907647K}, allowing a sustained growth of toroidal field.\\

\begin{figure*}[ht]
    \centering
    \includegraphics[width=0.95\textwidth]{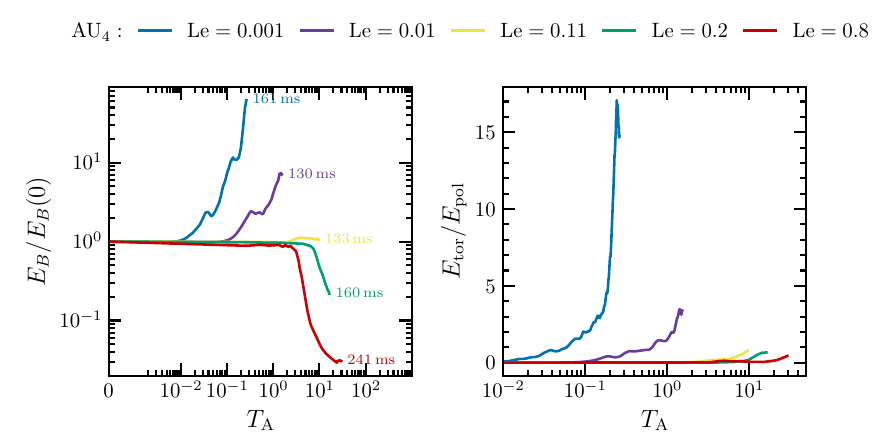}
    \caption{Evolution of the normalised magnetic energy (left) and the toroidal-to-poloidal energy ratio (right) for model $\rm{AU_4}$ at five initial field strengths. The $x$ axis is the elapsed
time in units of the \alfven crossing time.}
    \label{fig:au4_le}
\end{figure*}

Figure~\ref{fig:au4_le} shows the growth of the toroidal field for the models
spinning at $P = 1.52$~ms. At $\Le = 0.001$ and $\Le = 0.01$ the magnetic
energy grows by factors of $\approx 60$ and $\approx 8$ over the run, while at
$\Le = 0.2$ and $\Le = 0.8$ it falls to $22\%$ and $3\%$ of its initial value.
The model at $\Le = 0.11$ stays within $10\%$ of its initial energy. We show
the evolution against $T_{\rm A}$ because the large span in field strength
places these models on very different \alfven time-scales. By
$T_{\rm A} \approx 0.3$ the two growing models have already gained factors of
$5$--$60$ in magnetic energy, while the two decaying models are still flat at
unity. The growth at low $\Le$ is driven by winding. The right panel shows
that the initially poloidal field develops a toroidal component that reaches
$E_{\rm tor}/E_{\rm pol} \approx 17$ at $\Le = 0.001$ and $\approx 3.5$ at
$\Le = 0.01$, so almost all of the gained energy resides in the toroidal field
generated by the $\Omega$-effect acting against a field too weak to react back
on the flow. At $\Le = 0.2$ and $\Le = 0.8$ the ratio stays below unity for
the entire evolution. The low-$\Le$ runs are still in this early phase when
they terminate, and much longer simulations would be needed to determine the
field ratio these models eventually reach.

\section{Convergence with resolution}
\label{sec:convergence}
\begin{figure}
    \centering
    \includegraphics[width=\columnwidth]{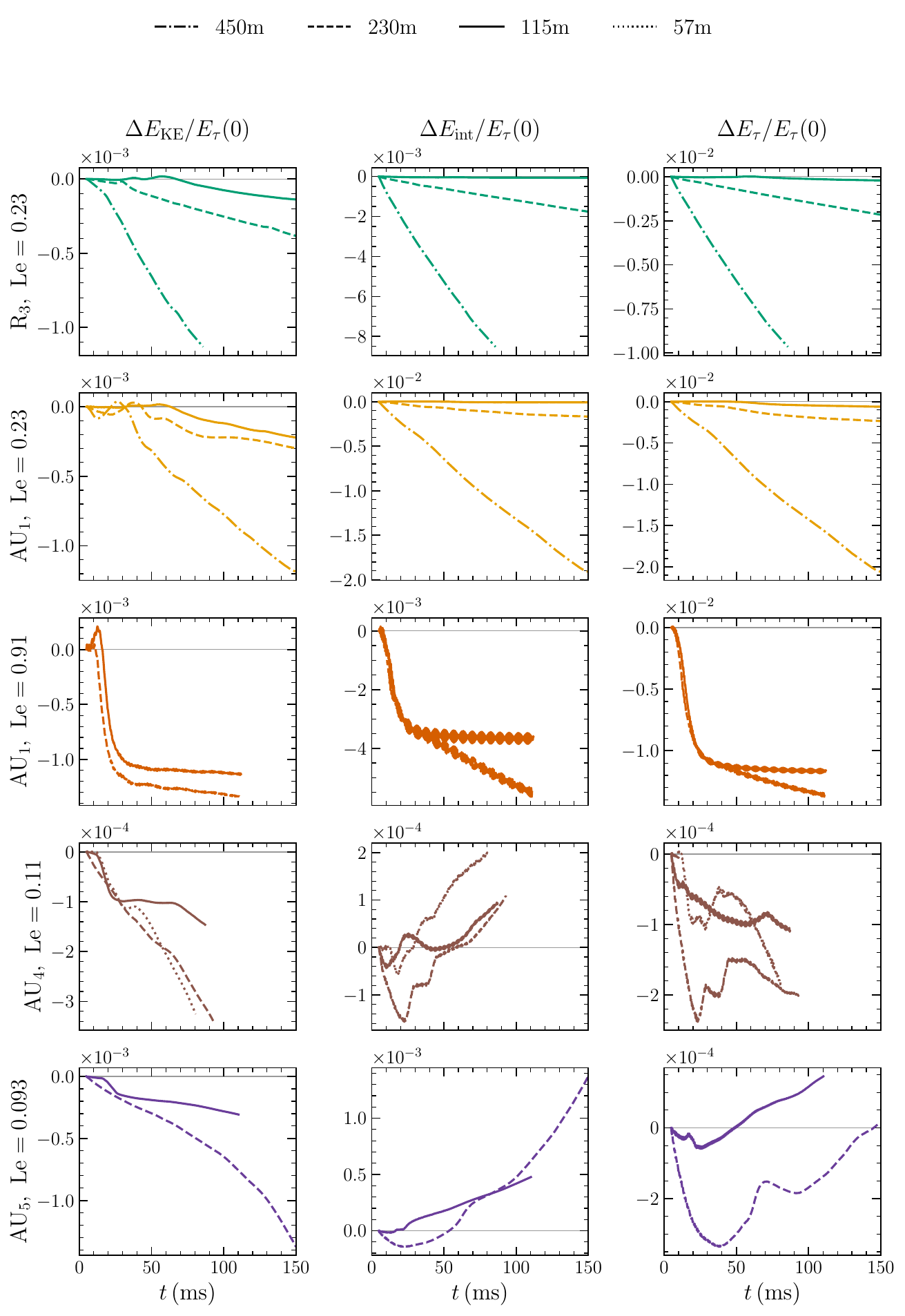}
    \caption{Energy conservation at resolutions from $450$~m to $57$~m for different models spanning
the range of Lehnert number. Columns give the kinetic, internal and total
energy, each as a deviation from its initial value normalised by $E_\tau(0)$.}
    \label{fig:convergence}
\end{figure}

\begin{figure}
    \centering
    \includegraphics[width=\columnwidth]{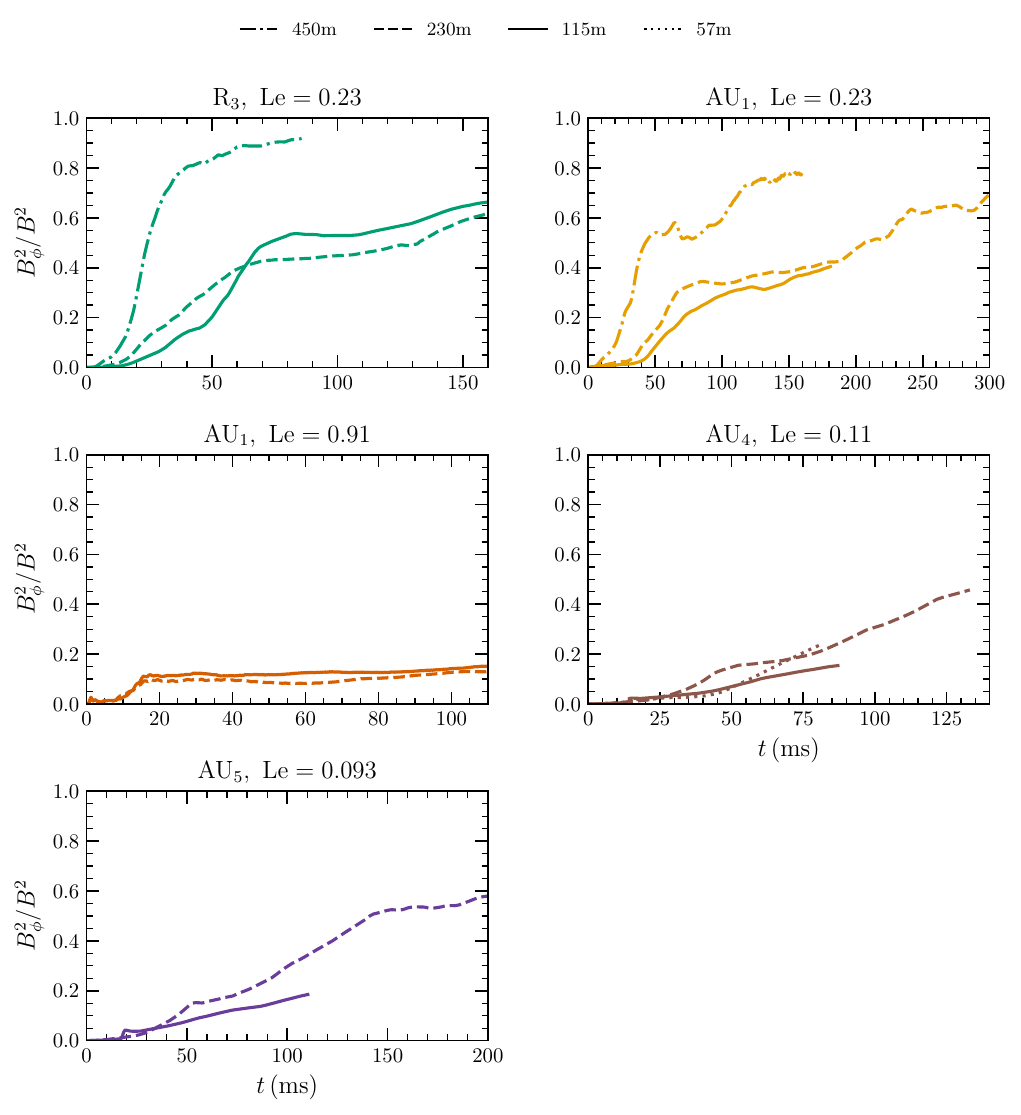}
    \caption{Toroidal energy fraction $B_\phi^2/B^2$ for the models used in the
convergence study. The line style shows the resolution, as given in the
legend.}
    \label{fig:toroidal_convergence}
\end{figure}

To assess the numerical convergence of our results we compare simulations at
resolutions, $450$~m, $230$~m and $115$~m (AU$_4$ has an additional $57$~m run), for five representative
models spanning the range of Lehnert
number covered by this work. Figure~\ref{fig:convergence}
shows the deviations of the kinetic energy $E_{\rm KE}$, the internal energy
$E_{\rm int}$ and the total energy
$E_\tau = E_{\rm KE} + E_{\rm int} + E_{\rm EM}$ \citep{Cook:2025zzy}, each
normalised by $E_\tau(0)$ and Figure~\ref{fig:toroidal_convergence} shows the evolution of the
toroidal field fraction $B_\phi^2/B^2$.

We find $450$~m runs to be sufficiently under-resolved. At this
resolution the toroidal field grows much faster than at the finer grids, and
the total energy drifts by about an order of magnitude more than in the
$230$~m runs.

For the rotation-dominated models, the total energy
error decreases consistently with resolution, and the $115$~m runs conserve
$E_\tau$ to the level of $10^{-4}$ over the full evolution. At the coarser
grids most of this error comes from drift in the internal energy. The toroidal fraction at $230$~m and $115$~m
follows the same evolution in both R$_3$ and AU$_1$. The two resolutions
differ mainly in the time at which the toroidal field begins to grow, and
they approach similar values as the system evolves towards saturation.

The quantities we use to identify the different evolutionary regimes are the
ratio of toroidal to total field energy and the growth or suppression of
instabilities. This ratio converges between the two finest resolutions as
the system approaches saturation. The non-axisymmetric modes grow from a seed
set by truncation error, whose amplitude depends on the grid, so the onset
and saturation times differ between resolutions while the saturated state
does not.

The low-Lehnert-number models AU$_4$ and AU$_5$ do not show the same
agreement between resolutions in $B_\phi^2/B^2$. In both models the toroidal
fraction is still growing at the end of the evolution. In these runs the evolution towards saturation is slow and the runs presented here remain far from the saturated state. Their total-energy errors are
nevertheless small, of order $10^{-4}$ of $E_\tau(0)$. Establishing
convergence of the toroidal fraction for these models to a final value will require
substantially longer evolutions at $115$~m and finer, which are beyond the
computational resources available for this study.

\section{Accuracy of the evolution}
\label{sec:constriants}

\begin{figure}
    \centering
    \includegraphics[width=\columnwidth]{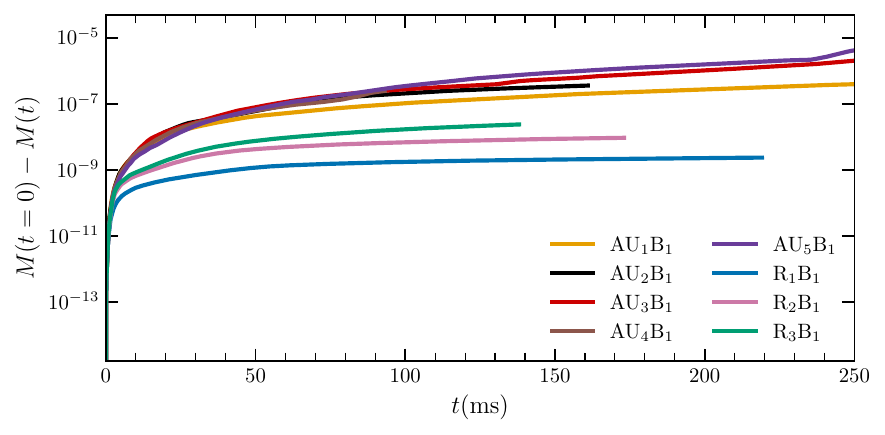}
    \caption{Loss of total rest mass from the computational domain, $M(t=0) - M(t)$, for the
    $\rm B_1$ series.}
    \label{fig:mloss}
\end{figure}

\begin{figure}
    \centering
    \includegraphics[width=\columnwidth]{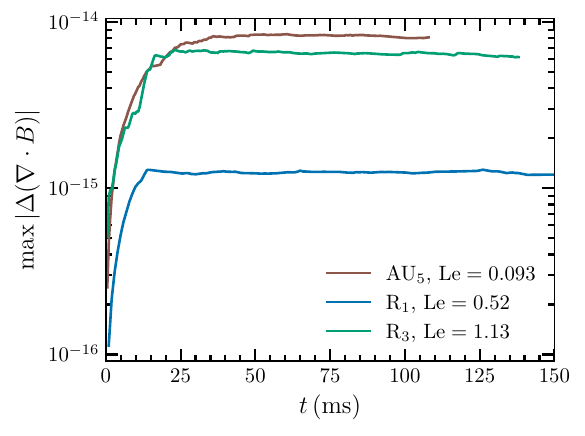}
    \caption{Maximum of the discrete divergence of the magnetic field over the
domain, $\max|\Delta(\nabla\cdot B)|$, for three models with different Lehnert numbers.}
    \label{fig:divb}
\end{figure}

We monitor the total rest mass in the computational domain. 
Figure~\ref{fig:mloss} shows its
departure from the initial value, $M(t=0) - M(t)$, for the $\rm B_1$
series. The deficit grows monotonically in every model initially. Most
of it develops within the first ${\sim}20$~ms, while the initial transient
relaxes the stellar surface onto the Cartesian grid, after which the curves
flatten into a slow secular drift.

The magnitude is higher for faster rotating models. The rapidly rotating AU models lose
between $10^{-7}$ and $10^{-6}$ by the end of their evolutions, with the
most rapidly rotating and most oblate model AU$_5$B$_1$ the largest,
whereas the slowly rotating R models lose one to two orders of magnitude
less, down to $2 \times 10^{-9}$ for R$_1$B$_1$. 
In every case the deficit stays
below $10^{-6}$ of the initial rest mass, so it is negligible for the
energetics discussed in Section~\ref{sec:energetics}.

We also monitor the solenoidal constraint, which the upwind constrained
transport scheme preserves by construction up to roundoff.
Figure~\ref{fig:divb} shows the maximum of the discrete divergence over
the domain for three models spanning the range of Lehnert number. In each
case it rises over the first ${\sim}15$--$25$~ms, 
and then settles onto a plateau that persists for
the remainder of the evolution.

\clearpage

\bibliographystyle{apsrev4-2}

\end{document}